\documentclass[11pt, a4paper, reqno]{amsart}
\usepackage[
    a4paper, 
    top=20mm,right=25mm,bottom=20mm,left=25mm
]{geometry}
\usepackage[T1]{fontenc}
\usepackage[english]{babel}
\usepackage{amsfonts}
\usepackage{amsmath}
\usepackage{amssymb}
\usepackage{amsthm}
\usepackage{thmtools}
\usepackage[mathscr]{euscript}
\usepackage{booktabs}
\usepackage{enumitem}
\usepackage{mathtools}
\usepackage{graphicx}
\usepackage{subfig}
\usepackage{tikz}
\usepackage{quiver}
\usepackage{tikz-3dplot}
\usepackage{pgfplots}
\pgfplotsset{compat=1.18}
\usepackage{hyperref}
\hypersetup{
    colorlinks,
    linkcolor={black},
    citecolor={black},
    urlcolor={black}
}
\usepackage{varioref}
\usepackage[nameinlink,capitalize]{cleveref}
\usepackage{orcidlink}
\usepackage{csquotes}
\usepackage[shortcuts]{extdash}
\usepackage{algpseudocode,algorithm}
\usepackage[
    style=alphabetic,
    maxbibnames=99,
    giveninits=true,
    block=none,
    url=false,
    eprint=false
]{biblatex}
\usepackage{todonotes}
\usepackage[shortcuts]{extdash}

\theoremstyle{plain}
\newtheorem{lemma}{Lemma}[section]
\newtheorem{proposition}[lemma]{Proposition}
\newtheorem{theorem}[lemma]{Theorem}
\newtheorem{corollary}[lemma]{Corollary}

\theoremstyle{definition}
\newtheorem{definition}[lemma]{Definition}
\newtheorem{example}[lemma]{Example}
\newtheorem{remark}[lemma]{Remark}
\newtheorem*{theorem*}{Theorem}

\newcommand{\N}{\mathbb{N}}

\newcommand{\R}{\mathbb{R}}
\newcommand{\E}{\mathbb{E}}

\newcommand{\cV}{\mathcal{V}}

\newcommand{\lex}{\Delta_{\text{lex}}}
\newcommand{\popp}{\Delta_{\text{Popp}}}

\DeclareMathOperator{\supp}{supp}
\DeclareMathOperator{\argmax}{argmax}

\makeatletter
\newenvironment{breakablealgorithm}
  {%
   \hspace{\parskip} 
   \begin{center}
     \refstepcounter{algorithm}%
     \hrule height.3pt depth0pt \kern-2pt%
     \renewcommand{\caption}[2][\relax]{%
       {\raggedright\textbf{\fname@algorithm~\thealgorithm} ##2\par}%
       \ifx\relax##1\relax %
         \addcontentsline{loa}{algorithm}{\protect\numberline{\thealgorithm}##2}%
       \else %
         \addcontentsline{loa}{algorithm}{\protect\numberline{\thealgorithm}##1}%
       \fi
       \kern2pt\hrule\kern2pt
     }
  }{%
     \kern2pt\hrule\relax%
   \end{center}
  }
\makeatother

\begin{document}

\title{Algebraic Study of Dependency Equilibria}

\author{Angelo El Saliby}
\address[Angelo El Saliby \orcidlink{0009-0007-3612-5648}]{Max Planck Institute for Mathematics in the Sciences Leipzig, Germany}
\email{angelo.el.saliby@mis.mpg.de}

\author{Moritz Jahn}
\address[Moritz Jahn \orcidlink{0009-0004-9523-0040}]{Technische Universit\"at Dresden, Germany}
\email{moritz\_peter.jahn@tu-dresden.de}

\author{Elke Neuhaus}
\address[Elke Neuhaus \orcidlink{0009-0000-8478-8891}]{Max Planck Institute for Mathematics in the Sciences Leipzig, Germany}
\email{elke.neuhaus@mis.mpg.de}

\author{Dominik Pultar}
\address[Dominik Pultar \orcidlink{0009-0000-5221-4789}]{University of Vienna, Austria}
\email{dominik.pultar@univie.ac.at}


\begin{abstract}
We prove that every Nash equilibrium is a dependency equilibrium and study the behavior of the latter at the boundary of the probability simplex, mainly using 
the characterization through Popper measures as proposed by W. Spohn. We provide an algorithm to decide whether any given point is a dependency equilibrium and in the case of binary two-players games we compute explicit linear constraints in the entries of the payoff matrices characterizing dependency equilibria on the boundary of the probability simplex. This result is also extended to two-players games where one player has only two strategies. Furthermore, we introduce the class of strategy differentiating games and we characterize for which of them there exists a dependency equilibrium Pareto-dominating all Nash equilibria. In particular, we show that this is the case for all games in the well known Prisoner's Dilemma Family. 
\end{abstract}

\maketitle

\section{Introduction}
Normal form games are a widely studied mathematical model for \emph{strategy games}, that is, situations involving ``\emph{two or more players each with partial control over the environment, where, in general,  the payoff of each player depends not only upon [their] actions but also upon the actions of others}'' \cite{Chapter7Game1981}. 
In essence, these objects are used to model games with rational players and have been widely studied through the lens of economics and philosophy \cite{Chapter7Game1981, ComputerScienceGame2008} with applications in several fields, like political \cite{GameTheoryPolitics2023}, social, and biological sciences \cite{colman1995}. While the wide field of \emph{game theory} more generally concerns the study of all kinds of multiplayer ``games'' for which there are different outcomes based on the actions of the players, in this work we will focus on this particular class of games. In this setting, games are studied both under the maxima of how \emph{one} player may maximize their own payoff or of how \emph{all} players maximize the sum of their payoffs. The most traditional and intuitive model of rational individual choices is the concept of \emph{Nash equilibria}, which are strategy profiles where no single player can improve their payoff by selecting another strategy as long as the other players do not deviate from theirs. However, it is known that Nash equilibria do not always give rise to the best \emph{societal} outcome \cite{ExperimentalGames1958}. Therefore, different notions of equilibria have been suggested. In this work, we focus on so-called \emph{dependency equilibria} (DE), an idea proposed by W. Spohn in \cite{DependencyEquilibriaCausal2001, DependencyEquilibria2007}. In this setting, the independence assumption on the players is dropped. Rather, the players maximize their \emph{conditional expected payoff}, conditioned on the assumption that no other player deviates from the commonly chosen strategy profile.

In the emerging field of \emph{algebraic game theory}, one uses algebro-geometric methods to investigate game-theoretic questions. In the case of dependency equilibria, the \emph{Spohn variety} is already known to be the correct geometric object for the study of \emph{totally mixed strategies}, i.e., strategies where each outcome has a positive probability \cite{GeometryDependencyEquilibria2022, DependencyEquilibriaBoundary2025, EllipticCurvesGame2025}. On the boundary of the probability simplex, dependency equilibria are thus far described via limits of sequences and hence not algebraic in general \cite{DependencyEquilibriaBoundary2025}.

The starting point of our investigation, due to \cite{spohn2025}, are so-called \emph{Popper measures}, which are an extension of the classical conditional probabilities that allow us to talk about probabilities conditioned on events with probability zero. %\emph{null} events. 
The characterization of dependency equilibria through Popper measures gives rise to an algebraic framework which we will use to show that every Nash equilibrium is a dependency equilibrium. 
Importantly, this shows that every game has at least one dependency equilibrium. 
This alternative definition also enables us to construct an effective algorithm to decide whether a given strategy is a dependency equilibrium: 
while there may exist infinitely many Popper extensions of a given probability distribution, 
we characterize the set of such extensions as a finite union of polytopes, 
reducing the problem of deciding whether a probability is a dependency equilibrium to a trivial optimization problem over convex domains.
Moreover, we characterize all the dependency equilibria in the special cases of $n \times 2$-games through elementary inequalities in the entries of the payoff matrices. 
Finally, we begin extending the systematic study of Nash equilibria of \cite{Topology2x2Games2006} to dependency equilibria. 
We introduce the class of \emph{strategy differentiating} games, 
which are games where no player can be indifferent to some of their strategies given any fixed choice of the other players. 
This is in complete analogy with the \emph{strict ordinal} games discussed in \cite{Topology2x2Games2006}. 
For this class of games, 
we completely identify the cases in which there exist dependency equilibria \emph{Pareto-dominating} all Nash equilibria. 
Pareto domination is the chosen societal utility measure employed, 
under which a strategy is considered more desirable than another if each player's expected payoff is higher.

The paper is structured as follows. In \cref{sec:prelims}, we introduce the usual notation for normal-form games and we recall the definition of dependency equilibria through limits (\cref{def:limDE}) and of the Spohn variety (\cref{def:spohn_variety}). Moreover, following \cite{spohn2025}, we introduce \emph{Popper measures} and \emph{lexicographic probabilities}, and we prove their equivalence. This leads to a characterization of dependency equilibria that does not involve limits (\cref{thm:lexDE_limDE}). In \cref{sec:existance-of-de}, we prove that every Nash equilibrium is a dependency equilibrium (\cref{cor:NE_DE}) and we use the aforementioned equivalence to show that there always exists at least one pure dependency equilibrium (\cref{lem:DE_vertex}). 
In \cref{sec:characterization}, we shift our focus to two-player games. We give a classifications of dependency equilibria in binary two-player games (\cref{thm:boundary-DE-two-player-binary-games}) and in $n\times 2$-games (\cref{thm:DE-two-by-n-games}).
In \cref{sec:2x2}, we give a classification of all strategy differentiating $2 \times 2$-games where the Nash equilibria are Pareto-dominated by a \emph{proper} dependency equilibrium (\cref{theorem:classification-of-dominating-DE}), that is, a dependency equilibrium that is not a Nash equilibrium. Finally, in \cref{sec:general} we construct an algorithm for deciding whether a given strategy is a dependency equilibrium in any normal-form game.

\section{Algebraic Equivalence of Dependency Equilibria}\label{sec:prelims}

We consider a finite set $I$ of \emph{players} each having a finite set of \emph{strategies} $S_i$ for $i \in I$. We define $S = \prod_{i \in I} S_i$ to be the set of \emph{pure strategies}. If $d_i := |S_i|$ defines the number of strategies of Player~$i$, then a \emph{(normal form) $\bigtimes_{i\in I}d_i$-game} is a tuple of mappings $X^{(i)} : S \to \R$ for $i \in I$. By $\Gamma$ we denote the set of all games $\gamma$ on some $S$.

For a given set of strategies $S$, we define the \emph{probability simplex} $\Delta(S)$ on $S$ to be the set of mappings $p : S \to [0,1]$ such that $\sum_{s \in S}p(s) = 1$. A mapping $p \in \Delta(S)$ is called a \emph{mixed strategy}. If $p_i \in \Delta(S_i)$ we define 
\[ p := \bigotimes_{i \in I}p_i : S \to [0,1], \quad s \mapsto \prod_{i\in I}p_i(s_i)\]
to be the \emph{independent strategy} of the $p_i$. The set of all independent strategies is denoted $\Delta_\perp(S)$. If a mixed strategy $p$ fulfills $p(s)>0$ for all $s\in S$ then $p$ is called a \emph{totally} mixed strategy. Let $\Delta^+(S)$ be the set of totally mixed strategies. For an element $s \in S$ and a player $i \in I$ we will use the notation $s = (s_i,s_{-i})$ where $s_i \in S_i$ and $s_{-i} \in S_{-i} := \prod_{j \in I, j \neq i} S_j$. Also let $p(s_i):=\sum_{s_{-i}\in S_{-i}}p(s_i, s_{-i})$ be the probability of Player~$i$ choosing strategy $s_i$ and $p(s_{-i}):=\sum_{s_i\in S_i}p(s_i,s_{-i})$.

A central aspect of the study of game theory is the search for mathematical frameworks which capture rational decision-making in games. One of the oldest and most well-studied such concepts are Nash equilibria.

\begin{definition}
\label{def:NE}
    Let $\gamma \in \Gamma$. Then $p \in \Delta_{\perp}(S)$ is a \emph{Nash equilibrium} (NE) if for all players $i$ and all strategies $s_i$, $s_i' \in S_i$ with $p(s_i) >0 $,
    \begin{equation}\label{eq:NE}
        \sum_{s_{-i}\in S_{-i}} X^{(i)}(s_i,s_{-i})p(s_{-i}) \geq \sum_{s_{-i}\in S_{-i}} X^{(i)}(s_i',s_{-i})p(s_{-i}).  
    \end{equation}
\end{definition}

In a NE, each player maximizes their expected payoff in the case that the other players keep their strategies fixed. Since the players act independently, this does not necessarily yield the best possible outcome.
We also want to study a different form of equilibria called dependency equilibria (DE). They were first introduced by Spohn in \cite{DependencyEquilibriaCausal2001,DependencyEquilibria2007}. The name comes from the fact that they assume some sort of dependency between the players, based on their expectations of each other. 

\begin{definition}[Definition~4 in \cite{spohn2025}]\label{def:limDE}
    Let $\gamma\in\Gamma$. Then $p\in\Delta(S)$ is a \emph{limit dependency equilibrium} (limDE) if there is a sequence $(p^{(r)})_{r\in \N}$ with $p^{(r)}\in \Delta^+(S)$ for all $r \in \N$ such that $\lim_{r\to\infty} p^{(r)} = p$ and, for all $i \in I$ and $s'_i \in S_i$,
    \begin{equation}\label{eq:limDE}
        \lim_{r\to\infty} \sum_{s \in S}X^{(i)}(s)p^{(r)}(s_{-i}\mid s_i)p^{(r)}(s_i)\geq \lim_{r\to\infty}\sum_{s_{-i}\in S_{-i}}X^{(i)}(s_i',s_{-i})p^{(r)}(s_{-i}\mid s_i').
    \end{equation}
    In this case we say that the sequence $p^{(r)}$ \emph{witnesses} that $p$ is a limDE.
\end{definition}

We will now introduce compact notation. Let $s_i \in S_i$ and $p$ a probability distribution. We denote the conditional expected payoff of player $i$ conditioned on strategy $s_i$ as
\[\E^{(i)}_{s_i}(p) := \sum_{s_{-i}\in S_{-i}} X^{(i)}(s_i, s_{-i})p(s_{-i}\mid s_i)\] 
and the expected payoff of player $i$ as $\E^{(i)}(p) := \sum_{s\in S} X^{(i)}(s)p(s) = \sum_{s_i \in S_i} \E^{(i)}_{s_i}(p)p(s_i)$.

Then we can express \eqref{eq:limDE} as
\begin{equation}\label{eq:limDE_compact}
    \lim_{r\to\infty}\E^{(i)}(p^{(r)}) \geq \lim_{r\to\infty} \E_{s_i'}^{(i)}(p^{(r)}) \quad \text{for all $s_{i}' \in S_i$}.
\end{equation}

To compare the outcome of different mixed strategies we will introduce the concept of (weak) Pareto-dominance. This is often used as a basic criterion of societal optimality.

\begin{definition}\label{def:pareto_dominates}
    Let $\gamma \in \Gamma$ be a game with mixed strategies $p,p'\in \Delta (S)$. Then $p$ \emph{Pareto-dominates} $p'$ if for all players $i\in I$
    \[\E^{(i)}(p)\ge  \E^{(i)}(p')\]
    and there exists a player $j$ such that the inequality is strict, namely
    \[\E^{(j)}(p) > \E^{(j)}(p').\]
    A mixed strategy $p$ is called \emph{Pareto-optimal} if there does not exist $p'\in\Delta(S)$ such that $p'$ Pareto-dominates $p$.
\end{definition}

The notion of Pareto\-/domination allows us to compare strategies against one another. Since there are mixed strategies where neither dominates the other, Pareto\-/domination corresponds to a partial order on the mixed strategies.

The starting point of the interaction with algebraic geometry and algebraic statistics is the so-called \emph{Spohn variety}. In \cref{thm:mixed_DE_spohn_variety} we will see that all DE lie on this variety, and as long as no marginal vanishes being a DE is equivalent to lying on the Spohn variety.

\begin{definition}\label{def:spohn_variety}
    The \emph{Spohn variety} $\cV_\gamma$ of a game $\gamma \in \Gamma$ is defined as the vanishing set of the $2 \times 2$-minors of the matrices $M_i \in \mathrm{Mat}^{S_i \times 2}(\R)$
    for $i \in I$ such that
    \[ M_i(s_i,1) = p(s_i), \quad M_i(s_i,2) = \sum_{s_{-i}\in S_{-i}} X^{(i)}(s_i,s_{-i}) p(s_i, s_{-i}).\]
\end{definition}

For a given game $\gamma \in \Gamma$ the Spohn variety $\cV_\gamma$ is intrinsically connected to the DE of $\gamma$. In general, the Spohn variety captures the DE in the interior, although not every boundary point in the Spohn variety might be a DE.
The former can be immediately seen from the following Lemma. 

\begin{lemma}\label{lem:limDE_2}
    A sequence $(p^{(r)})_{r\in \N}$ in $\Delta^+(S)$ satisfies \eqref{eq:limDE} if and only if it satisfies
    \begin{equation}\label{eq:limDE_2}
        \lim_{r\to\infty} \E_{s_i}^{(i)}(p^{(r)}) \geq \lim_{r\to\infty} \E_{s_i'}^{(i)}(p^{(r)})
    \end{equation}
    for all $i \in I, s_i, s_i' \in S_i$ with $p(s_i) > 0$. In other words, a point $p\in\Delta(S)$ is a DE if it is the limit of such a sequence.
\end{lemma}

\begin{proof}
    Starting from \eqref{eq:limDE_2}, we can add terms with $p(s_i) = 0$ and sum to obtain
    \begin{align*}
        \lim_{r\to\infty} \E^{(i)}(p^{(r)}) &= \sum_{s_i \in S_i}\lim_{r\to\infty} p^{(r)}(s_i)\E_{s_i}^{(i)}(p^{(r)})\\
        &=\sum_{s_i\mid p(s_i)>0}\lim_{r\to\infty} p^{(r)}(s_i)\E_{s_i}^{(i)}(p^{(r)}) \\ 
        & \geq \sum_{s_i\mid p(s_i)>0}\lim_{r\to\infty}p^{(r)}(s_i) \E_{s_i'}^{(i)}(p^{(r)})=\lim_{r\to\infty} \E_{s_i'}^{(i)}(p^{(r)}).
    \end{align*}
    This is exactly \eqref{eq:limDE_compact}, a reformulation of \eqref{eq:limDE}.

    Starting from \eqref{eq:limDE_compact}, we observe that
    \begin{align*}
        \lim_{r\to\infty} \E^{(i)}(p^{(r)}) &= \sum_{s_i \in S_i} \underbrace{\lim_{r\to\infty} \E_{s_i}^{(i)}(p^{(r)})}_{\leq \lim_{r \to \infty} \E^{(i)}(p^{(r)})}p^{(r)}(s_i) \\
        &\leq \sum_{s_i \in S_i}\lim_{r\to\infty}\E^{(i)}(p^{(r)})p^{(r)}(s_i) = \lim_{r\to\infty}\E^{(i)}(p^{(r)}),
    \end{align*}
    yielding equality. We conclude that 
    \[\lim_{r\to\infty}\E^{(i)}_{s_i}(p^{(r)})p^{(r)}(s_i) = \lim_{r\to\infty} \E^{(i)}(p^{(r)})p^{(r)}(s_i)\]
    for all $s_i \in S_i$. Therefore, $\lim_{r\to\infty}\E_{s_i}^{(i)}(p^{(r)}) = \lim_{r\to\infty}\E^{(i)}(p^{(r)})$ for all $s_i \in S_i$ and $p(s_i) = \lim_{r\to\infty} p^{(r)}(s_i) \neq 0$.
\end{proof}

Note that this can be seen as an alternative definition of limDEs, which has been used in most other references such as \cite{DependencyEquilibria2007} and \cite{GeometryDependencyEquilibria2022}.

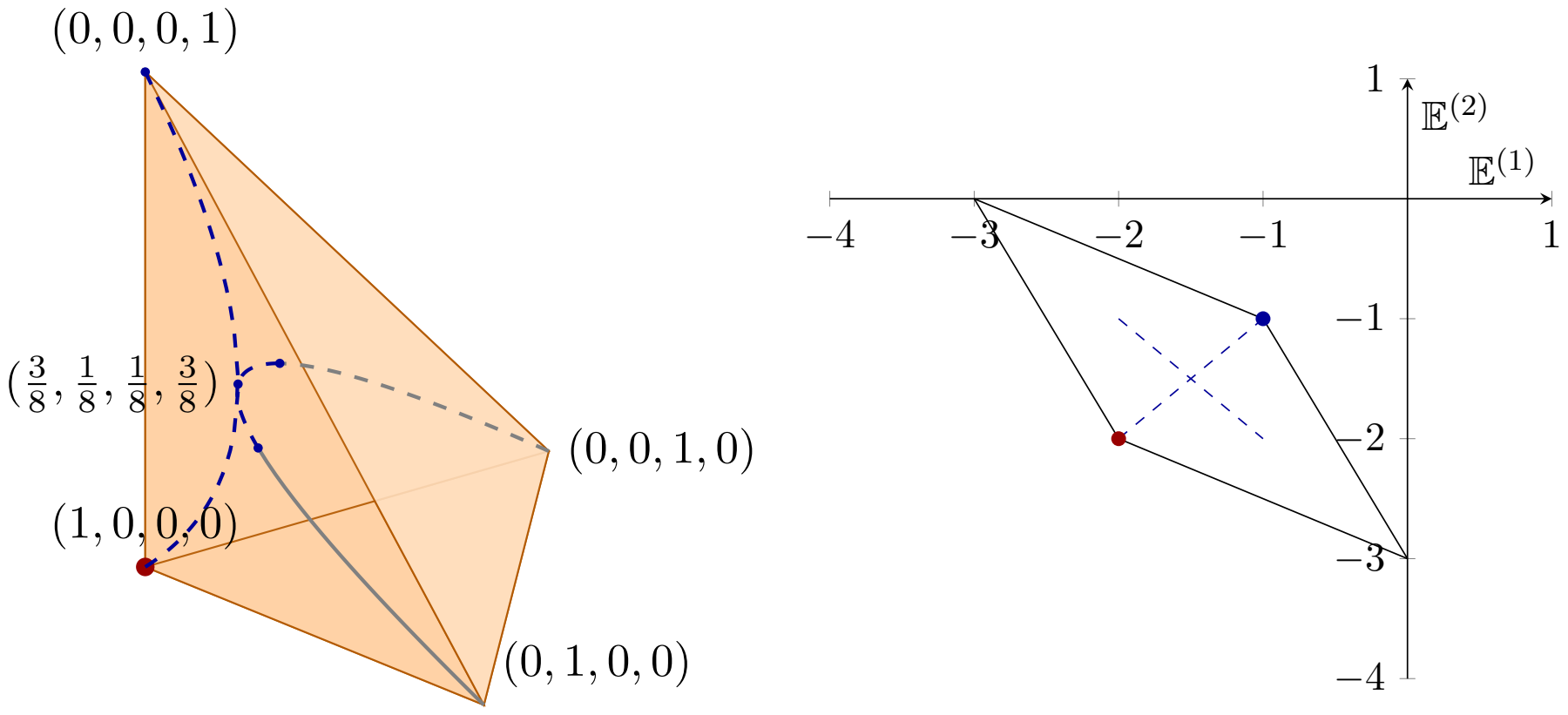
\begin{figure}[H]
\tdplotsetmaincoords{70}{50}
\subfloat[Probability simplex]{
\begin{tikzpicture}[tdplot_main_coords, scale=4,
    vertex/.style={circle, fill=white, inner sep=1pt},
    label/.style={font=\small, text=black}
]

\coordinate (O) at (0,0,0);
\coordinate (A) at (1,0,0);
\coordinate (B) at (0,1,0);
\coordinate (C) at (0,0,1);
\coordinate (P1) at (1/3, 0, 1/3);
\coordinate (P2) at (0.125, 0.125, 0.375);
\coordinate (Q1) at (0, 1/3, 1/3);

\filldraw[fill=orange!35, draw=orange!70!black, opacity=.9]
    (O) -- (A) -- (B) -- cycle;

\filldraw[fill=orange!35, draw=orange!70!black, opacity=.9]
    (O) -- (A) -- (C) -- cycle;

\filldraw[fill=orange!35, draw=orange!70!black, opacity=.9]
    (O) -- (B) -- (C) -- cycle;

\filldraw[fill=orange!25, draw=orange!70!black, opacity=.9]
    (A) -- (B) -- (C) -- cycle;

\fill[blue!60!black] (C) circle (0.25pt);
\fill[red!60!black] (O) circle (0.5pt);

\draw[blue!60!black,dashed, thick] plot[variable=\t,domain=1/3:3/8]
    ({(1-2*\t+sqrt(1-8/3*\t))/(2)},{(1-2*\t-sqrt(1-8/3*\t))/(2)},{\t});

\draw[gray, thick] plot[variable=\t, domain=0:1/3]
    ({(1-2*\t+sqrt(1-8/3*\t))/(2)},{(1-2*\t-sqrt(1-8/3*\t))/(2)},{\t});

\draw[blue!60!black, dashed, thick] plot[variable=\t, domain=1/3:3/8]
    ({(1-2*\t-sqrt(1-8/3*\t))/(2)},{(1-2*\t+sqrt(1-8/3*\t))/(2)},{\t});

\draw[gray, dashed, thick] plot[variable=\t, domain=0:1/3]
    ({(1-2*\t-sqrt(1-8/3*\t))/(2)},{(1-2*\t+sqrt(1-8/3*\t))/(2)},{\t});

\draw[blue!60!black, dashed, thick] plot[variable=\t, domain=0:1/8]
    ({\t},{\t},{(1-2*\t+sqrt(1-8*\t))/(2)});

\draw[blue!60!black, dashed, thick] plot[variable=\t, domain=0:1/8]
    ({\t},{\t},{(1-2*\t-sqrt(1-8*\t))/(2)});

\fill[blue!60!black] (P1) circle (0.25pt);
\fill[blue!60!black] (P2) circle (0.25pt);
\fill[blue!60!black] (Q1) circle (0.25pt);

\node[label, above right] at (A) {$(0,1,0,0)$};
\node[label, right]       at (B) {$(0,0,1,0)$};
\node[label, above]       at (C) {$(0,0,0,1)$};
\node[label, above]       at (O) {$(1,0,0,0)$};
\node[label, left]        at (P2) {$(\frac{3}{8},\frac{1}{8},\frac{1}{8},\frac{3}{8})$};

\end{tikzpicture}}
\subfloat[Payoff regions]{
\begin{tikzpicture}[scale = 0.8]
    \begin{axis}[
        axis lines = middle,
        xmin=-4, xmax=1,
        ymin=-4, ymax=1,
        xtick distance=1,
        ytick distance=1,
        xlabel={$\E^{(1)}$},
        ylabel={$\E^{(2)}$}
    ]
        \draw (-3,0) -- (-1,-1);
        \draw (-1,-1) -- (0,-3);
        \draw (-3,0) -- (-2,-2);
        \draw (-2,-2) -- (0,-3);
    
        \draw[color=blue!60!black, dashed] (-2,-2) -- (-1,-1);
        \draw[color=blue!60!black, dashed] (-2,-1) -- (-1,-2);
    
        \fill[red!60!black] (-2,-2) circle (2pt);
        \fill[blue!60!black] (-1,-1) circle (2pt); 
    \end{axis}
\end{tikzpicture}}
\caption{Probability simplex and corresponding payoff regions of the instance of ``Prisoner's dilemma'' discussed in \cref{ex:prisoners_dilemma}. The unique NE is marked red, the Spohn variety without DE gray, and the DE blue and dashed.}
\label{fig:prisoners_dilemma}
\end{figure}

\begin{example}\label{ex:prisoners_dilemma}
    Consider the $2 \times 2$-game given by the following table. 
    \begin{figure}[H]
    \begin{tabular}{|c|c|c|}\hline
                    & Silent    & Testify   \\\hline
        Silent      & $(-1,-1)$ & $(0,-3)$  \\\hline
        Testify     & $(-3,0)$  & $(-2,-2)$ \\\hline
    \end{tabular}
    \end{figure}
    This is an instance of the classical so-called ``Prisoner's dilemma''. The unique NE is given by
    \[ (1,0) \otimes (1,0) = (1,0,0,0). \]

    By the results above we can characterize the set of DE as follows.
    \begin{enumerate}
        \item $\left(q,\frac{1-2q+\sqrt{1-\frac{8}{3}q}}{2},\frac{1-2q-\sqrt{1-\frac{8}{3}q}}{2},q\right)$ for $q\in\left[\frac{1}{3},\frac{3}{8}\right]$
        \item $\left(q,\frac{1-2q-\sqrt{1-\frac{8}{3}q}}{2},\frac{1-2q+\sqrt{1-\frac{8}{3}q}}{2},q\right)$ for $q\in\left[\frac{1}{3},\frac{3}{8}\right]$
        \item $\left(\frac{1-2q+\sqrt{1-8q}}{2},q,q,\frac{1-2q-\sqrt{1-8q}}{2}\right)$ for $q\in\left[0,\frac{1}{8}\right]$
        \item $\left(\frac{1-2q-\sqrt{1-8q}}{2},q,q,\frac{1-2q+\sqrt{1-8q}}{2}\right)$ for $q\in\left[0,\frac{1}{8}\right]$
    \end{enumerate}

    Notice that the vertices $(0,1,0,0),(0,0,1,0)$ lie on the Spohn variety and correspond to the first two parametrizations with $q=0$. However, they are not DE.

    The Spohn variety, the NE, and the DE are illustrated left in \cref{fig:prisoners_dilemma}. The right side of the figure shows the corresponding expected payoffs (\emph{payoff projection}). There, one can see that the DE $(1,0,0,0)$ Pareto-dominates the NE. Indeed for this game all proper DE Pareto-dominate the NE.
\end{example}

\subsection{Describing DE with Popper measures}

We want to give an equivalent definition of limDE that does not include limits. 
This would enable a more algebraic approach to DE also on the boundary of the probability simplex.
Right now, the conditional probabilities $p^{(r)}(\cdot \mid s_i)$ appearing in \eqref{eq:limDE} might not be defined as $r \to \infty$. This motivates the use of probabilistic concepts extending the usual notion of conditional probability $p(A\mid B)$ in the case where $p(B) = 0$. 

The following characterization will use results from an unpublished manuscript by Spohn, Radzvilas, and Rothfus \cite{spohn2025}. Statements and definitions appearing there are marked as such and all mathematical propositions are proved as usual.

\begin{definition}[\cite{SetIndependentAxioms1938}, Definition~6 in \cite{spohn2025}]\label{def:popper-measure}
    A \emph{Popper measure} $P$ for $S$ is a partial function $P(\cdot \mid \cdot): 2^S \times 2^S \to [0,1]$ such that
    \begin{enumerate}
        \item $P(A\mid B)$ is defined for all $A \subseteq S$ and all $B \subseteq S$ with $P(B\mid C) > 0$ for some $C \subseteq S$;
        \item $P(\cdot \mid B)$ is a probability measure for $S$ if defined and $P(B \mid B) = 1$;
        \item $P(A \cap B\mid C) = P(A\mid B\cap C)P(B\mid C)$, whenever $P(A\mid B\cap C)$ is defined. 
    \end{enumerate}
   Let $\popp (S)$ be the set of all Popper measures for $S$. We will write $P(A)$ for $P(A\mid S)$. Moreover, we denote by $\popp^\ast(S)$ the set of Popper measures $P$ for $S$ for which $P(\cdot\mid s_i)$ is defined for all $s_i \in S_i, i \in [n].$
\end{definition}

\begin{definition}[Definition~7 in \cite{spohn2025}]
    A finite sequence $\lambda := (\lambda_0,\dots,\lambda_q)$ of probability measures on $S$ is a \emph{lexicographic probability} if, for each $0\leq k\leq q-1$, we have that $\lambda_{k+1}$ satisfies 
    \begin{equation*}
        \lambda_{k+1}\bigl(\{s \in S : \lambda_l(s) = 0 \text{ for all } l \leq k\}\bigr) = 1.
    \end{equation*} 
    We denote by $\Delta_{\text{lex}} (S)$ the set of all such sequences. We define \begin{equation*}
        \deg(A):=\min\{k: \lambda_k(A)>0\}
    \end{equation*} to be the \emph{degree} of $A \subseteq S$. For singletons $s \in S$ let $\deg(s) = \deg(\{s\})$. 
\end{definition}

\begin{lemma}[Lemma~1 in \cite{spohn2025}; see also \cite{RepresentationalConditionalProbabilities1976,RepresentationPopperMeasures1986}]\label{lem:lex_popper} 
    We have the following correspondence.
    \begin{enumerate}
        \item Let $\lambda \in \lex(S)$ and define the partial function $P:2^S\times 2^S\rightarrow [0,1] $ by 
        \begin{equation*}
        P(A \mid B) := \lambda_k(A\mid B),
        \end{equation*}
        where $k$ is the degree of $B$ with respect to $\lambda$. Then $P$ is a Popper measure for $S$.
        \item Let $P \in \popp(S)$. Define $\lambda_0 := P(\cdot \mid S)$ and $T_0 := \{s \in S : \lambda_0(s) > 0\}$. For $k\geq 0$ iteratively define $T_k := \{s \in S : \lambda_k(s) > 0\}$ and, if $P$ is defined conditioned on 
        %\begin{equation*}
            $S \setminus \bigcup_{\ell\leq k} T_l,$
        %\end{equation*}
        then set 
        \begin{equation*}
            \lambda_{k+1} := P\left(\cdot \mid S \setminus \bigcup_{\ell\leq k} T_l\right).
            \end{equation*}
            Finally, let $q$ be the largest integer for which $\lambda_q$ is defined. Then $(\lambda_0, \dots, \lambda_q)$ is a lexicographic probability for $S$. Moreover, if we let $T := \bigcup_{\ell\leq q} T_\ell$, then $P(A\mid B)$ is defined if and only if $B \cap T \neq \emptyset$.
    \end{enumerate}
\end{lemma}

We are now prepared to state a second definition of DE. 

\begin{definition}[Definition~8 in \cite{spohn2025}]\label{def:lexDE}
    Let $\gamma\in\Gamma$. Then a \emph{lexicographic dependency equilibrium} (lexDE) is a Popper measure $P\in \popp^\ast(S)$ such that for all $i \in I$ and $s_i,s'_i \in S_i$ with $P(s_i) > 0$ we have 
    \begin{equation}\label{eq:lexDE}
        \sum_{s_{-i}\in S_{-i}} X^{(i)}(s_i,s_{-i})P(s_{-i}\mid s_i) \geq \sum_{s_{-i}\in S_{-i}}X^{(i)}(s_i',s_{-i})P(s_{-i}\mid s'_i).
    \end{equation}
\end{definition}

\begin{theorem}[Theorem~6 in \cite{spohn2025}]\label{thm:lexDE_limDE}
    Let $\gamma \in \Gamma$ . We have the following correspondence.
    \begin{enumerate}
        \item If $P$ is a lexDE for $\gamma$, then $p := P(\cdot \mid S)$ is a limDE for $\gamma$.
        \item If $p$ is a limDE for $\gamma$, then there exists a lexDE $P \in \popp^\ast(S)$ for $\gamma$ such that $p = P(\cdot \mid S)$.
    \end{enumerate}
\end{theorem}

\cref{thm:lexDE_limDE} is why we will simply speak of DE instead of limDE or lexDE. The proof uses the following lemma.

\begin{lemma}[Lemma~6 in \cite{spohn2025}]\label{lem:lexDE_limDE}
    We have the following correspondence.
    \begin{enumerate}
        \item Let the sequence $(p^{(r)})_{r\in \N}$ of distributions $p^{(r)} \in \Delta(S)$ be such that for some $T \subseteq S$ the limit $\lim_{r\to\infty} p^{(r)}(A\mid B)$ exists for all $A, B \subseteq S$ with $B \cap T \neq \emptyset$. Then $P$ defined by $P(A\mid B) = \lim_{r\to\infty} p^{(r)}(A\mid B)$ for all such $A, B \subseteq S$ is a Popper measure for $S$.
        \item For each Popper measure $P$ for $S$ there is a sequence $(p^{(r)})_{r\in \N}$ of distributions $p^{(r)} \in \Delta(S)$ and $T \subseteq S$ such that $P(A\mid B) = \lim_{r\to\infty} p^{(r)}(A\mid B)$ for all $A, B \subseteq S$ with $B \cap T \neq \emptyset$.
    \end{enumerate}
\end{lemma}

\begin{proof}
    \textbf{(1).} All the condition in the definition of Popper measures are preserved by taking limits.

    \textbf{(2).} By \cref{lem:lex_popper} item (2) there exists a lexicographic probability $\lambda=(\lambda_0,\dots,\lambda_q)$ corresponding to $P$ and a set $T$ on which $P$ is defined in its second argument. For $\varepsilon>0$, let $p_\varepsilon$ be the corresponding normalization of the measure $p_\varepsilon':=\sum_{j=0}^q\varepsilon^j\lambda_j$. Calculate 
    \begin{align*}
        \lim_{\varepsilon\to 0}p_\varepsilon(A\mid B) =\lim_{\varepsilon\to 0}\frac{p_\varepsilon(A\cap B)}{p_\varepsilon(B)} 
        =\lim_{\varepsilon\to 0}\frac{\sum_{j=0}^q\varepsilon^j\lambda_j(A\cap B)}{\sum_{j=0}^q\varepsilon^j\lambda_j(B)} 
        =\lim_{\varepsilon\to 0}\frac{\varepsilon^k\lambda_k(A\cap B)}{\varepsilon^\ell\lambda_\ell(B)}
    \end{align*}
    where $k,\ell$ are minimal such that $\lambda_k(A\cap B),\lambda_\ell(B)>0$ as the other terms can be disregarded due to the limit. We first consider the case $k=\ell$. Then the term is just equal to $P(A\mid B)$ for all $\varepsilon$. The other case that $k\neq \ell$ implies $k>\ell$ by the definition of lexicographic probabilities and thus $\lim_{\varepsilon\to 0}\frac{\varepsilon^k\lambda_k(A\cap B)}{\varepsilon^\ell\lambda_\ell(B)}=0$ which corresponds to $P(A\mid B)$ being zero as $\lambda_\ell(A\cap B)=0$.

    Now we choose the sequence of probability measures $p_{\frac{1}{r}}$ for large enough $r$. This gives rise to the wanted sequence of distributions.
\end{proof}

\begin{proof}[Proof of \cref{thm:lexDE_limDE}]
    \textbf{(1).} Let $P$ be a lexDE. Then by Lemma~\ref{lem:lexDE_limDE} item (2) there exists a sequence $(p^{(r)})_{r\in\N}$ with $p^{(r)} \in \Delta(S)$ which converges to $P$ for all $A, B \subseteq S$ such that $P(A \mid B)$ is defined. Let $p = \lim_{r\to\infty}p^{(r)}$. Then $p$ is a limDE, because
    \begin{align}
        \lim_{r\to\infty} \sum_{s_{-i}\in S_{-i}} X^{(i)}(s_i,s_{-i})p^{(r)}(s_{-i}\mid s_{i}) &= \sum_{s_{-i} \in S_{-i}} X^{(i)}(s_i,s_{-i})P(s_{-i}\mid s_i) \label{eq:proof_lexlim_1} \\
        \lim_{r\to\infty} \sum_{s_{-i}\in S_{-i}}X^{(i)}(s_{i}',s_{-i})p^{(r)}(s_{-i}\mid s'_{i}) &= \sum_{s_{-i}\in S_{-i}}X^{(i)}(s'_i,s_{-i})P(s_{-i}\mid s'_{i}) \label{eq:proof_lexlim_2}
    \end{align}
    for all $s_i, s_i' \in S_i$ with $p(s_i)=P(s_i) > 0$.

    \textbf{(2).} If $p$ is limDE then there is a sequence that is a witness of this fact. Since $p^{(r)} \in \Delta^+(S)$ we conclude that $p^{(r)}(A\mid B)$ is defined for all $A, B \subseteq S$. Moreover, $p^{(r)}$ are bounded in the interval $[0,1]$. Therefore, for each $A, B \subseteq S$ the sequence $p^{(r)}(A\mid B)$ has to have converging subsequences. After identifying $p^{(r)}$ with those converging subsequences for all the finite possibilities $A, B \subseteq S$, we may assume that $p^{(r)}$ itself convergences for all $A, B \subseteq S$. By Lemma~\ref{lem:lexDE_limDE} item (1), this gives rise to a Popper measure $P \in \popp^\ast(S)$ which must be a lexDE since \eqref{eq:proof_lexlim_1} and \eqref{eq:proof_lexlim_2} still hold.
\end{proof}

We can now prove the previously hinted at connection between the Spohn variety and DE. In \cite[Lemma~3.9]{DependencyEquilibriaBoundary2025} it was already shown that every that all DE lie on the Spohn variety, but they use a slightly different definition. We restate this for our definition and once again formalize how DE correspond to Popper measures with all marginals defined below. 

\begin{theorem}\label{thm:mixed_DE_spohn_variety}
    Let $\gamma \in \Gamma$ be a game
    and $\mathcal{V}_\gamma$ be the corresponding Spohn variety.
    Then all DE of the game are contained in the intersection of the Spohn variety with $\Delta(S)$. 
    Let $\Theta := \{p\in \Delta(S) \mid \forall i\in I, s_i\in S_i: p(s_i)>0 \}$ be the set of Popper measures for which all marginals are defined and denote by $\mathcal{E}_\gamma$ the set of DE of $\gamma$. Then \begin{equation*}
        \mathcal{E}_{\gamma}\cap \Theta = \mathcal{V}_X\cap \Theta.
    \end{equation*}
\end{theorem}

\begin{proof}
    Let $p$ be an arbitrary DE of $\gamma$. Then by \cref{def:lexDE}, there exists $P$ extending $p$ such that for all $i\in[n]$ and all $s_i,s_i'\in S_i$ with $p(s_i)>0:$ $\E^{(i)}_{s_i}(P)\ge \E^{(i)}_{s_i'}(P)$. We will prove $p\in\mathcal{V}_X$.

    \textbf{Case~1:} $p(s_i)>0$ and $p(s_i')>0$. 
    Then by swapping $s_i$ with $s_i'$ we get $\E^{(i)}_{s_i}(P)\ge \E^{(i)}_{s_i'}(P)\ge\E^{(i)}_{s_i}(P)$ hence equality must hold. Multiplying with $p(s_i)p(s_i')$ yields as wanted 
    \[ p(s_i)\sum_{s_{-i}\in S_{-i}}p(s_i',s_{-i})X^{(i)}(s_i',s_{-i}) = p(s_i')\sum_{s_{-i}\in S_{-i}}p(s_i,s_{-i})X^{(i)}(s_i,s_{-i}). \]

    \textbf{Case~2:} One of $p(s_i)$ and $p(s_i')$ are zero, then without loss of generality suppose $p(s_i)=0$.
    Then $p(s_i,s_{-i})=0$ for all $s_{-i}\in S_{-i}$. Hence, 
    \[ p(s_i)\sum_{s_{-i}\in S_{-i}}p(s_i',s_{-i})X^{(i)}(s_i',s_{-i}) = p(s_i')\sum_{s_{-i}\in S_{-i}}p(s_i,s_{-i})X^{(i)}(s_i,s_{-i}) \]
    is true as both sides are equal to zero.
\end{proof}

\section{Existence of DE}\label{sec:existance-of-de}

In this section we prove that every NE is also a DE. This result was previously known for generic games \cite[Corollary~3.20]{DependencyEquilibriaBoundary2025}. Therefore, DE can indeed be seen as a proper generalization of NE. As every game has a NE, this also proves that every game admits at least one DE. We will also observe that for every game there is at least one vertex which is DE. 

\begin{lemma}\label{thm:NE_seq}
    If $p$ is a NE then there exists a sequence $(p^{(r)})_{r\in \N}$ in $\Delta_\perp(S) \cap \Delta^+(S)$ converging to $p$.
\end{lemma}

\begin{proof}
    Let $\ell_i$ be the cardinality of the set $\{s_i \in S_i : p(s_i) = 0\}$.
    We define $p^{(r)}$ to be the independent probability distribution uniquely determined by
    \[ p^{(r)}(s_i) = \begin{cases}
        \frac{1}{r} & \text{if } p(s_i) = 0 \\
        \left(1 - \frac{\ell_i}{r}\right)p(s_i) & \text{else.} 
    \end{cases}\]
    One can verify that for all $r$ the tuple $p^{(r)}$ lies in the interior of the probability simplex and the sequence $(p^{(r)})_{r\in\mathbb{N}}$ converges to $p$.
\end{proof}

\begin{theorem}\label{cor:NE_DE}
    For every game $\gamma \in \Gamma$, every NE is a DE. In particular, a DE exists.
   %Let $p \in \Delta_{\perp}(S)$ be a NE and $(p^{(r)})_{r\in \N}$ be a sequence in $\Delta_{\perp}(S)\cap \Delta^+(S)$ converging to $p$. Then $p^{(r)}$ witnesses that $p$ is a DE in \eqref{eq:limDE}.
\end{theorem}

\begin{proof}
    Let $p \in \Delta_{\perp}(S)$ be a NE and take $(p^{(r)})_{r\in \N}$ to be the sequence in $\Delta_{\perp}(S)\cap \Delta^+(S)$ from Lemma \ref{thm:NE_seq}. 
    Consider the sequence $p^{(r)}(s_{-i} \mid s_i)$. Then $p^{(r)}(s_{-i} \mid s_i)=p^{(r)}(s_{-i})$ as $p^{(r)}\in \Delta_\perp (S)$ is an independent probability distribution. So the limit $\lim_{r\to\infty}p^{(r)}(s_{-i}\mid s_i)=\lim_{r\to\infty}p^{(r)}(s_{-i})=p(s_{-i})$ already exists. For all $s_i,s_i'$ with $p(s_i)>0$ we have the following.
    \begin{align*}
        \lim_{r\to\infty} \sum_{s_{-i}\in S_{-i}} X^{(i)}(s_i,s_{-i})p^{(r)}(s_{-i}\mid s_i) &= \lim_{r\to\infty} \sum_{s_{-i}\in S_{-i}} X^{(i)}(s_i,s_{-i})p^{(r)}(s_{-i}) \\
        &= \sum_{s_{-i} \in S_{-i}} X^{(i)}(s_i,s_{-i})p(s_{-i})\\
        &\geq \sum_{s_{-i}\in S_{-i}} X^{(i)}(s_i',s_{-i})p(s_{-i}) \\
        &= \lim_{r\to\infty} \sum_{s_{-i}\in S_{-i}} X^{(i)}(s_i',s_{-i})p^{(r)}(s_{-i}) \\
        &= \lim_{r\to\infty} \sum_{s_{-i}\in S_{-i}} X^{(i)}(s_i',s_{-i})p^{(r)}(s_{-i}\mid s_i')
    \end{align*}
    Hence, the inequalities in \eqref{eq:limDE_2} are satisfied and $p$ is a limDE (and therefore a DE). 
\end{proof}

%\begin{corollary}\label{cor:NE_DE}
%    For every game $\gamma \in \Gamma$, every NE is a DE. In particular, a DE exists.
%\end{corollary}

\cref{cor:NE_DE} is why we call a DE, which is not an NE, a \emph{proper} DE. Moreover, we can even state that one of the (finite) vertices of the game is a DE. 

\begin{theorem}\label{lem:DE_vertex}
    For every game $\gamma\in \Gamma$ there exists a pure DE.
\end{theorem}

\begin{proof}
    We will show this with induction on the number $n$ of players. For $n=1$ one can just take the strategy with the highest payoff. Clearly, this is a DE.

    Suppose $n > 1$ and the statement is true for all games with $n-1$ players. Let $s_n\in S_n$ be a strategy for player $n$. Consider the set $S_{-n}$ with $X(*,s_n)$ as a game with $n-1$ players. Then by the induction assumption there exists a pure strategy $q\in S_{-n}$ which is a DE. Call it $q_{s_n}$, the corresponding Popper measure $Q_{s_n}$, and the corresponding lexicographic probability $\lambda^{s_n}$.

    Let $s_n':=\argmax_{s_n\in S_n}\{X^{(n)}(q_{s_n},s_n)\}$. We claim that $p:=(q_{s_n'},s_n')$ 
    is a DE. Let $d$ be the highest degree in $\lambda^{s_n'}$. Let $\iota: S_{-n}\rightarrow S$ be the embedding defined by $\iota(s_{-n}):=(s_{-n},s_n')$. Define a lexicographic probability as follows: For $0\le k \le d$ define $\lambda_k^*$ as the probability measure such that $\lambda_k^*\circ\iota=\lambda_k^{s_n'}$.
    Then define $\lambda_{d+1}^*$ as the probability measure with $\lambda_{d+1}^*(q_{s_n},s_n):=\frac{1}{d_n-1}$ for $s_n\neq s_n'$.
    Let $\lambda_{d+2}^*$ be any probability measure on the remaining pure strategies $\bigl(S_{-n}\times (S_n\setminus \{s_n'\})\bigr)\setminus \{(q_{s_n},s_n): s_n\in S_n\}$.

    We claim that the Popper measure $P$
    corresponding to the lexicographic probability given by
    $\lambda=(\lambda_0^*,\dots \lambda_d^*, \lambda_{d+1}^*,\lambda_{d+2}^*)$ is a lexDE extending $p$. This shows that $p$ is a DE.
    
    Let us verify the inequalities \eqref{eq:lexDE}.
    First, let $i\in [n-1]$ and $P(s_i)>0$. Define $\E_{s_i,s_n}^{(i)}$ as the expected payoff of player~$i$ conditioned on choosing strategy $s_i$ in the `sub-game' where player~$n$ has chosen $s_n$. We claim that
    \[\E^{(i)}_{s_i}(P)=\E^{(i)}_{s_i,s_n'}(P)=\E^{(i)}_{s_i,s_n'}(Q_{s_n'})\ge\E^{(i)}_{s_i',s_n'}(Q_{s_n'})=\E^{(i)}_{s_i',s_n'}(P)=\E^{(i)}_{s_i'}(P).\]
    Indeed, by definition of $\lambda$, $\deg(s_n',s_i)\le d<\deg (s)$ for all $s\not \in S_{-n}\times s_n'$, which implies the first and last equality. The other ones follow from the embedding of the lexicographic probability. The inequality holds because $q_{s_n'}$ is a DE in the subgame and $Q_{s_n}(s_i)=P(s_i)>0$. \\
    Now, the only element $s_n \in S_n$ to satisfy $P(s_n)>0$ is $s_n'$. For $s_n=s_n'$, the inequality $\E^{(n)}_{s_n'}(P)\ge \E^{(n)}_{s_n}(P)$ is clearly fulfilled as both sides are equal.
    Hence, it is enough to look at $s_n\in S_n$ with $s_n\neq s_{n'}$. Indeed, we observe that
    \begin{align*}
        \E^{(n)}_{s_n'}(P) &=X^{(n)}(q_{s_n'},s_n'), \\
        \E^{(n)}_{s_n}(P) &=\sum_{q\in S_{-n}}\frac{\lambda_{d+1}(q,s_n)}{\lambda_{d+1}(s_n)}X^{(n)}(q,s_n) \\
        &=\frac{\frac{1}{d_n-1}}{\frac{1}{d_n-1}}X^{(n)}(q_{s_n},s_n) \\
        &=X^{(n)}(q_{s_n},s_n)\le X^{(n)}(q_{s_n'},s_n'). \qedhere
    \end{align*} 
\end{proof}

The following closure lemma will be useful in later sections.

\begin{lemma}[Theorem~1 in \cite{spohn2025}]\label{lem:DE_vertex_dom}
    Let $\gamma\in\Gamma$ be a game and $p$ be a DE. If $p'$ is a pure strategy that Pareto-dominates $p$, then $p'$ is also a DE.
\end{lemma}

\begin{proof}
    Let $\lambda=(\lambda_0,\lambda_1,\dots \lambda_q)$ with $\lambda_0=p$ be the lexicographic probability associated with $p$ and $P$ the associated Popper measure. Let $s'$ be the pure strategy which corresponds to $p'$.
    We will construct the lexicographic probability $\lambda'$ which witnesses that $p'$ is a DE. Let $d:=\deg_\lambda(s')$.

    \textbf{Case~1:} $\lambda_d(s')=1$.
    In this case set the measure to be $\lambda'=(p',\lambda_0,\dots,\widehat{\lambda_d},\dots, \lambda_q)$, omitting $\lambda_d$.
    
    \textbf{Case~2:} $\lambda_d(s') < 1$.
    In this case set $\tilde{\lambda}_d(A):=\frac{\lambda_d(A\setminus \{s'\})}{1-\lambda_d(\{s'\})}$ and
    $\lambda'=(p',\lambda_0,\dots \tilde{\lambda}_d,\dots \lambda_q)$. Let $P'$ be the Popper measure associated to $\lambda'$.
    
    Since $p'$ Pareto-dominates $p$ we know that
    $\E^{(i)}(p') \geq \E^{(i)}(p) $
    for all players $i$. Since $p'$ is a vertex, if $p'(s_i) > 0$ for some strategy $s_i \in S_i$, then already $p'(s_i) = 1$. We conclude that $\E^{(i)}(p') = \E^{(i)}_{s_i}(p')$.

    If, in the other case, $p'(s_i) = 0$, we then have
    \[ \E^{(i)}(p') \geq \E^{(i)}(p) \geq \E^{(i)}_{s_i}(P).\]
    By the definition of $\lambda'$ and $p'(s_i)=0$ we know $P'(s_{-i}\mid s_i)=P(s_{-i}\mid s_i)$ for all $s_{-i}\in S_{-i}$, hence
    $\E^{(i)}_{s_i}(P)=\E^{(i)}_{s_i}(P').$
    Hence overall
    \[ \E^{(i)}(p') \geq \E^{(i)}(p) \geq \E^{(i)}_{s_i}(P)=\E^{(i)}_{s_i}(P')\]
    as wanted.
    All in all, this verifies \cref{def:lexDE} for $p'$,  certifying that $p'$ is DE. 
\end{proof}

We will generalize \cref{lem:DE_vertex_dom}. 
The proof of the needed inequalities will be analogous to above after the incorporation of the Popper measure corresponding to $p$ onto $p'$.

\begin{proposition}\label{prop:p_in_spohn_dom_DE}
    Let $\gamma\in\Gamma$ be a game and let $p$ be a DE. If $p'$ is a mixed strategy in the Spohn variety and it Pareto-dominates $p$, then $p'$ is also a DE.
\end{proposition}

\begin{proof}
    Let $P$ be a Popper measure extending $p$ and such that it satisfies the conditions of \cref{def:lexDE}, and let $\lambda=(\lambda_0,\lambda_1,\dots,\lambda_q)$ be the corresponding lexicographic probability. Denote by $(T_0, T_1\dots, T_q)$ the supports of the entries of $\lambda$. We will construct a lexicographic probability $\lambda'$ which witnesses that $p'$ is a DE. Ideally, we would like to define a Popper measure $P'$ extending $p'$ satisfying \begin{equation}\label{eq:proof-spohn-and-pareto-dominating-implies-de}
        P'(\cdot \mid s_i) := \left\{\begin{array}{cl}
             p'(\,\,\cdot\,\, \mid s_i)& \text{ if } \,\,p(s_i) \neq 0 \\
             P(\,\,\cdot\,\, \mid s_i)& \text{ otherwise. } 
        \end{array}\right.
    \end{equation}
    This would imply that whenever $p'(s_i) =0$, then $\mathbb{E}^{(i)}_{s_i}(P') = \mathbb{E}^{(i)}_{s_i}(P)$, essentially proving the desired result. 
    However, to actually construct such a Popper measure we need to make use of lexicographic probabilities.  Start with $\lambda'_0:=p'$ and  let \begin{equation*}
        \theta(n):=\biggl|\bigl\{0\le k\le n: T_k\subseteq \supp(p')\bigr\}\biggr|.
    \end{equation*}
    We now construct a lexicographic probability $\lambda'$ by appropriately restricting $\lambda$ to $S\setminus \supp(p')$. In doing so, some entries $\lambda_d$ of $\lambda$ have to be discarded, namely when $\supp(\lambda_d)\subset \supp(p')$. Hence, we can interpret $\theta(n)$ as the number of entries to be discarded in the sub-tuple $(\lambda_0, \dots, \lambda_n)$, and $q+1-\theta(q)$ will be the length of $\lambda'$. For any $j$ with $0\le j \le q-\theta(q)$, let $k$ be the minimal solution to $j=k-\theta(k)$  
    and define
    \[ \lambda'_{j+1}(A):=\frac{\lambda_k\big(A\setminus \supp(p')\big)}{1-\lambda_k\big(T_k\cap\supp(p')\big)}. \]
    Notice that such a $k$ always exists, since the function $k\mapsto k-\theta(k)$ can, when increasing $k$ by one, only remain unchanged or increase by one.
    
    This is indeed a probability measure on $T'_{j+1}:=T_k\setminus \supp(p')$ since, by the definition of $k$, it holds that $\theta(k)-\theta(k-1)=0$ and hence that $T_k\not\subset \supp(p')$. By letting $T'_0 := \supp p'$, we have that the $T'_{j}$'s are a partition of $S$ and $\lambda':=(\lambda'_0,\lambda'_1,\dots ,\lambda'_{q-\theta(q)+1})$ is a lexicographic probability extending $p'$.
    
    Finally, we check that $P'$, the Popper measure associated to $\lambda'$, witnesses that $p'$ is a DE.
    
    If $p'(s_i)>0$ then 
    \[ \E^{(i)}(p')\ge \E^{(i)}_{s_i}(p')\]
    by the fact that $p'$ lies on the Spohn variety.
    
    If $p'(s_i)=0$ then it holds that
    \[  \E^{(i)}(p')\ge \E^{(i)}(p)\ge \E^{(i)}_{s_i}(P)=\E^{(i)}_{s_i}(P'),\]
    where the first inequality comes from the assumption that $p'$ Pareto-dominates $p$, the second is true by the fact that $p$ is a DE, and the last equality stems from the definition of $\lambda'$, which is such that \cref{eq:proof-spohn-and-pareto-dominating-implies-de} holds for $P'$.
\end{proof}

\begin{figure}[H]
\tdplotsetmaincoords{70}{100}
\begin{tikzpicture}[tdplot_main_coords,
    scale=3,
    vertex/.style={circle, fill=white, inner sep=1pt},
    label/.style={font=\small, text=black}
]

\coordinate (O) at (0,0,0);
\coordinate (A) at (1,0,0);
\coordinate (B) at (0,1,0);
\coordinate (C) at (0,0,1);

\coordinate (P1) at (.6,.4,0);
\coordinate (P2) at (.2,0,.4);

\filldraw[fill=orange!35, draw=orange!70!black, opacity=.9]
    (O) -- (A) -- (B) -- cycle;

\filldraw[fill=orange!35, draw=orange!70!black, opacity=.9]
    (O) -- (A) -- (C) -- cycle;

\filldraw[fill=orange!35, draw=orange!70!black, opacity=.9]
    (O) -- (B) -- (C) -- cycle;

\filldraw[fill=orange!25, draw=orange!70!black, opacity=.9]
    (A) -- (B) -- (C) -- cycle;

\draw[blue!60!black, dashed, thick]
    (A) -- (B);

\fill[red!60!black] (C) circle (0.5pt);
\fill[red!60!black] (O) circle (0.5pt);
\fill[red!60!black] (9/25,4/25,6/25) circle (0.5pt);

\draw[blue!60!black, dashed, thick]
    (P1) -- (P2);

\fill[blue!60!black] (P1) circle (0.25pt);
\fill[blue!60!black] (P2) circle (0.25pt);

\node[label, left]  at (A) {$(0,1,0,0)$};
\node[label, right] at (B) {$(0,0,1,0)$};
\node[label, above] at (C) {$(0,0,0,1)$};
\node[label, left]  at (O) {$(1,0,0,0)$};

\node[label, below, blue!60!black]       
    at (P1) {$(0,\frac{3}{5},\frac{2}{5},0)$};
\node[label, above, blue!60!black]       
    at (P2) {$(\frac{2}{5},\frac{1}{5},0,\frac{2}{5})$};

\end{tikzpicture}
\caption{The probability simplex of \cref{ex:bach-straw}. The NE (red), Spohn variety, and DE (both blue) are marked. The Spohn variety and DE coincide.}
\label{pic:back-straw}
\end{figure}
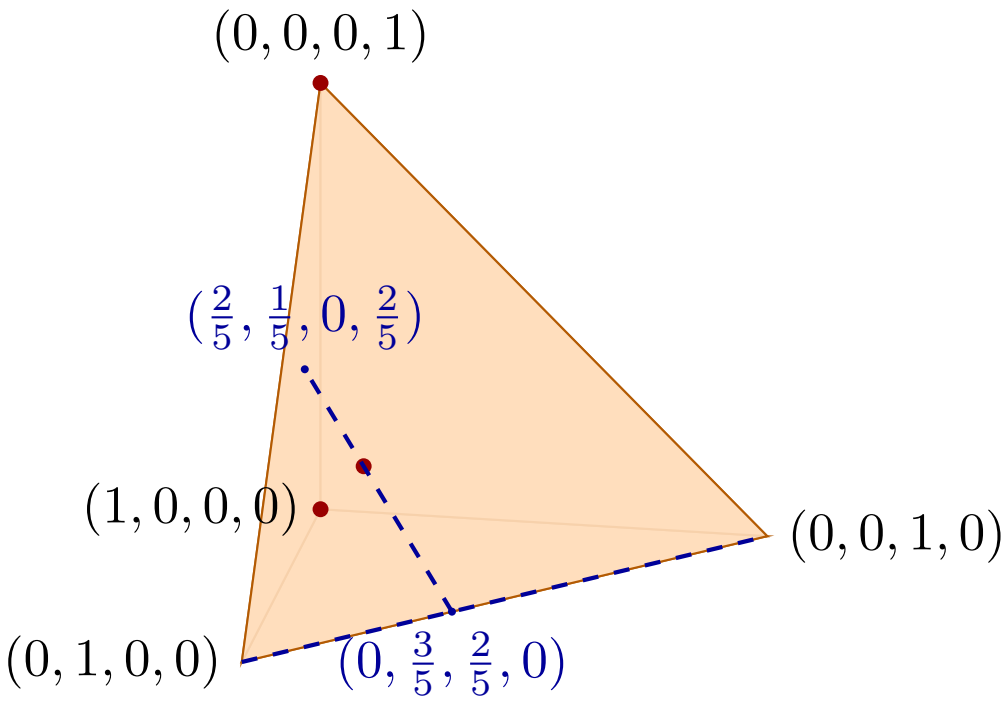

\begin{example}[Bach--Stravinsky; see also {\cite[Example~3.1]{GeometryDependencyEquilibria2022}}]\label{ex:bach-straw}
    Consider the $2 \times 2$-game given by the following table commonly known as ``Bach--Stravinsky''. 
    \begin{figure}[H]
    \begin{tabular}{|c|c|c|}\hline
                    & Bach & Stravinsky \\\hline
        Bach        & $(3,2)$ & $(0,0)$ \\\hline
        Stravinsky  & $(0,0)$ & $(2,3)$ \\\hline
    \end{tabular}
    \end{figure}
    One can prove that this game has the 3 NE
    \begin{align*}
        p_1 = \left(\frac{3}{5},\frac{2}{5}\right)\otimes \left(\frac{2}{5},\frac{3}{5}\right), \quad
        p_2 = (1,0) \otimes (1,0), \quad
        p_3 = (0,1) \otimes (0,1).
    \end{align*}
    By \cref{cor:NE_DE}, each of those NE is also a DE. For $p_1$, since $p_1$ is already a totally mixed strategy, this is witnessed by the constant sequence $p^{(r)}_1= p$. The corresponding Popper measure is also just $p$ as all conditional probabilities are already well-defined. For the other 2 NE we can apply \cref{thm:NE_seq} to find converging sequences. For $p_2$ we define the sequence $p^{(r)}_2=(1-\frac{1}{r},\frac{1}{r})\otimes(1-\frac{1}{r},\frac{1}{r})$. Here, the corresponding Popper measure fulfills $P(s_{-i}\mid s_i)=P(s_{-i})=p(s_i)$. The game is symmetric in the players, so for $p_3$ we find the similar sequence $p^{(r)}_3=(\frac{1}{r},1-\frac{1}{r})\otimes (\frac{1}{r},1-\frac{1}{r})$.

    Moreover, the game also contains DE which are not NE. The following gives a full classification of the DE in the game.
    \begin{enumerate}
        \item $(1,0,0,0)$ which corresponds to $p_2$
        \item $(0,0,0,1)$ which corresponds to $p_3$
        \item $(0,q,1-q,0) \text{ for all } q\in[0,1]$
        \item $(q,\frac{3}{5}-q,\frac{2}{5}-q,q) \text{ for all } q\in[0,\frac{2}{5}]$; the NE $p_1$ corresponds to the case that $q = \frac{6}{25}$
    \end{enumerate}
    
    All DE lie on the Spohn variety (\cref{thm:mixed_DE_spohn_variety}). Decomposing the Spohn variety in \texttt{Macaulay2} \cite{M2} with the help of the \texttt{GameTheory.m2} package
    \cite{GameTheorySource, connelly2025} results into the following ideals 
    \[\langle p_{11}, p_{22}\rangle, \langle 2p_{12}-3p_{21}-p_{22}, p_{11}-p_{22}\rangle, \langle 2p_{12}+3p_{21},3p_{11}p_{21}+p_{11}p_{22}+3p_{21}p_{22}\rangle.\] 
    Intersecting them with $\Delta(S)$ and parametrization yields the collections $(0,q,1-q,0)$, $(q,\frac{3}{5}-q,\frac{2}{5}-q,q)$ and the vertices $(1,0,0,0)$ and $(0,0,0,1)$. By applying \cref{thm:vertex-DE-two-player-binary-games}, for all $4$ vertices we get that they are DE. In all other cases the relevant conditional probabilities are already well-defined by $p$, so we can just take the Popper measure $P=p$ and see that they are indeed DE. The NE and DE can be seen in Fig.\ \ref{pic:back-straw}.
\end{example}

\section{Characterization of DE for Small Games}\label{sec:characterization}

In the case of $2 \times 2$-games, the families of Popper measures extending any given probability distribution are relatively easy to characterize. This leads us to a very simple combinatorial description of all non-totally-mixed DE for $n\times 2$ games. 

In this chapter, for $2\times2$-games we sometimes use $X_{i,j}$ instead of $X(i,j)$ for the entries of the payoff tables to shorten the expressions.

\begin{theorem}[Pure DE in $2\times 2$-games]\label{thm:vertex-DE-two-player-binary-games}
    Let $\gamma = (X^{(1)}, X^{(2)}) \in \Gamma$ be a $2\times 2$-game and let $p  \in\Delta(S)$ be a pure strategy
    such that $p_{\alpha \beta} =1$ for some $(\alpha, \beta)\in[2]\times[2]$.
    Let $\alpha'\in[2]\setminus \{\alpha\}$ and $\beta'\in[2]\setminus\{\beta\}$. Then $p$ is a DE if and only if \begin{equation*}
        \begin{cases}
            X^{(1)}_{\alpha, \beta} \geq \min\bigl\{X^{(1)}_{\alpha', 1}, X^{(1)}_{\alpha', 2}\bigr\} \\
            X^{(2)}_{\alpha, \beta} \geq \min\bigl\{X^{(2)}_{1, \beta'}, X^{(2)}_{2, \beta'}\bigr\}.
        \end{cases}
    \end{equation*}
\end{theorem}

\begin{proof}
    By \cref{def:lexDE}, $p$ is a DE if and only if there exists a corresponding Popper measure~$P$ with \ref{eq:lexDE}. Such a Popper measure $P$, by the fact that only $p(\alpha +),p(+ \beta) >0$, is characterized by
    \begin{align*}
        X^{(1)}_{\alpha, 1}P(+1\mid \alpha +) + X^{(1)}_{\alpha, 2}P(+2\mid \alpha +) &\geq X^{(1)}_{\alpha',1}P(+1\mid \alpha'+) + X^{(1)}_{\alpha',2}P(+2\mid \alpha' +) \\
        \iff X^{(1)}_{\alpha, \beta} &\geq cX^{(1)}_{\alpha',1}+(1-c)X^{(1)}_{\alpha',2}
    \end{align*}
    where $c := P(+1\mid \alpha'+)$ and secondly
    \begin{align*}
        X^{(2)}_{1,\beta}P(1+\mid +\beta) + X^{(2)}_{2,\beta}P(2+\mid +\beta) &\geq X^{(2)}_{1,\beta'}P(1+\mid +\beta')+X^{(2)}_{2,\beta'}P(2+\mid +\beta') \\
        \iff X^{(2)}_{\alpha,\beta} &\geq d X^{(2)}_{1,\beta'}+(1-d)X^{(2)}_{2,\beta'}
    \end{align*}
    where $d := P(1+\mid +\beta')$. This already shows one implication. Conversely,
    we will show that for every $c,d \in \{0,1\}$ we can choose a sequence $p^{(r)}_{c,d}$ of probability distributions such that they convergence to a Popper measure $P$ such that $P(+1\mid \alpha'+) = c$ and $P(1+\mid +\beta') = d$ and $P(\cdot \mid S)=p$. This Popper measure is then a lexDE.

    So let $c,d \in \{0,1\}$ be fixed. The sequence of distributions has to satisfy the following properties.
    \begin{align*}
        c &= 0 & p^{(r)}_{c,d}(\alpha',1) &= o\bigl(p^{(r)}_{c,d}(\alpha',2)\bigr) \\
        c &= 1 & p^{(r)}_{c,d}(\alpha',2) &= o\bigl(p^{(r)}_{c,d}(\alpha',1)\bigr)\\
        d &= 0 & p^{(r)}_{c,d}(1, \beta') &=  o\bigl(p^{(r)}_{c,d}(2, \beta')\bigr) \\
        d &= 1 & p^{(r)}_{c,d}(2, \beta') &=  o\bigl(p^{(r)}_{c,d}(1, \beta')\bigr)
    \end{align*}
    Now suppose we choose $k,k',\ell,\ell'$ with $\{k,k'\} = \{\ell,\ell'\} = [2]$ such that
    \[ p^{(r)}_{c,d}(\alpha',k) = o\bigl(p_{c,d}^{r}(\alpha',k')\bigr) \quad\text{and}\quad p^{(r)}_{c,d}(\ell,\beta') = o\bigl(p^{(r)}_{c,d}(\ell',\beta')\bigr).\]
    We consider the following case distinction. If $(\alpha',k') = (\ell,\beta')$ we can choose
    \[ p^{(r)}_{c,d}(\alpha',k) = \frac{1}{r^3},\quad p^{(r)}_{c,d} = (\alpha',k') = \frac{1}{r^2},\quad\text{and}\quad p^{(r)}_{c,d}(\ell',\beta') = \frac{1}{r}.\]
    Note that this is well-defined since, firstly, clearly $(\alpha',k)\neq (\alpha',k')$. Secondly, if $(\alpha',k) = (\ell',\beta')$ then $(\alpha',k') = (\ell,\beta)$ which is a contradiction to the case assumption.

    If $(\ell',\beta')=(\alpha',k)$ we can choose
    \[ p^{(r)}_{c,d}(\ell,\beta')=\frac{1}{r^3},\quad p^{(r)}_{c,d}(\ell',\beta')=\frac{1}{r^2},\quad\text{and}\quad p^{(r)}_{c,d}(\ell,\beta')=\frac{1}{r}.\]
    One can show that this is well-defined similar to the case above.

    Finally, if both $(\alpha',k') \neq (\ell,\beta')$ and $(\ell',\beta') \neq (\alpha',k)$ we choose
    \[ p^{(r)}_{c,d}(\alpha',k) = p^{(r)}_{c,d}(\ell,\beta') = \frac{1}{r^2} \quad\text{and}\quad p^{(r)}_{c,d}(\alpha',k') = p^{(r)}_{c,d}(\ell',\beta') = \frac{1}{r}.\]
    In every case, all values of $p^{(r)}_{c,d}$ are determined except for $p^{(r)}_{c,d}(\alpha, \beta)$. For those, we simply choose
    \[ p^{(r)}_{c,d}(\alpha,\beta) = 1 - p^{(r)}_{c,d}(\alpha,\beta') - p^{(r)}_{c,d}(\alpha',\beta) -p^{(r)}_{c,d}(\alpha',\beta')\]
    such that indeed $p^{(r)}_{c,d} \in \Delta^+(S)$. 
\end{proof}

\begin{theorem}[Boundary DE in $2\times 2$-games]\label{thm:boundary-DE-two-player-binary-games}
Let $\gamma = (X^{(1)}, X^{(2)}) \in \Gamma$ be a $2 \times 2$-game and let $p\in\Delta(S)$ be a strategy which is not pure but some marginal vanishes. 
Without loss of generality, say it is given by Player~2 choosing Strategy~1, such that $p_{1,2}=p_{2,2} = 0$, $p_{1,1}=\mu$, $p_{2,1}=1-\mu$ with $\mu\in(0,1)$. Then $p$ is a DE if and only if \begin{equation}\label{eq:bdd_DE_2_player}
    \left\{\begin{array}{l}
          X^{(1)}_{1,1}=X^{(1)}_{2,1}\\
          \mu X^{(2)}_{1, 1}+(1-\mu)X^{(2)}_{2, 1}  \geq \min\bigl\{X^{(2)}_{1, 2}, X^{(2)}_{2, 2}\bigr\}.
    \end{array}\right.
\end{equation}
\end{theorem}

\begin{proof}
    By \cref{def:lexDE} and the fact that $p(1+),p(2+),p(+1)>0$ and $p(+2)=0$, $p$ being a DE is equivalent to
    \begin{align}
        X^{(1)}_{1,1}P(1,1\mid 1+)+X^{(1)}_{1,2}P(1,2\mid 1+) &\geq X^{(1)}_{2,1}P(2,1\mid 2+)+X^{(1)}_{2,2}P(2,2\mid 2+) \label{eq:bdd_DE_1} \\
        X^{(1)}_{2,1}P(2,1\mid 2+)+X^{(1)}_{2,2}P(2,2\mid 2+) &\geq X^{(1)}_{1,1}P(1,1\mid 1+)+X^{(1)}_{1,2}P(1,2\mid 1+) \label{eq:bdd_DE_2} \\
        X^{(2)}_{1,1}P(1,1\mid +1)+X^{(2)}_{2,1}P(2,1\mid +1) &\geq X^{(2)}_{1,2}P(1,2\mid +2)+X^{(2)}_{2,2}P(2,2\mid +2) \label{eq:bdd_DE_3}
    \end{align}
    for a corresponding Popper measure $P$.
    Inequalities \eqref{eq:bdd_DE_1} and \eqref{eq:bdd_DE_2} just simplify to $X^{(1)}_{1,1}\geq X^{(1)}_{2,1}$, and $X^{(1)}_{2,1}\geq X^{(1)}_{1,1}$ which together are equivalent to $X^{(1)}_{1,1}=X^{(1)}_{2,1}$.
    
    Inequality \eqref{eq:bdd_DE_3}, however, depends on the Popper measure in the way that \eqref{eq:bdd_DE_3} simplifies to $X^{(2)}_{1,1}\mu+X^{(2)}_{2,1}(1-\mu)\geq X^{(2)}_{1,2}P(1,2\mid +2)+X^{(2)}_{2,2}P(2,2\mid +2)$. Since the right-hand side is a convex combination of $X^{(2)}_{1,2}$ and $X^{(2)}_{2,2}$, for the second inequality of the claim to be equivalent to this, we only need to show that there exists Popper measures with $P(1,2 \mid +2)=0$ and with $P(1,2 \mid +2)=1$. This can be achieved by taking the corresponded Popper measure from \cref{lem:lexDE_limDE} to be the following sequences for large enough $r$: $(\mu-\frac{1}{r^2}-\frac{1}{r}, \frac{1}{r^2},1-\mu,\frac{1}{r})$ or in the second case $(\mu-\frac{1}{r^2}-\frac{1}{r}, \frac{1}{r},1-\mu,\frac{1}{r^2})$.
\end{proof}

\begin{remark}
By relabeling the strategies in \cref{thm:boundary-DE-two-player-binary-games} we obtain a characterization of all possible DE with a vanishing marginal. 
%We spell the arising inequalities out for future reference. For that l
Let $\mu \in (0,1)$.
\begin{align*}
    p = (0,0,\mu, 1-\mu) \quad &\text{yields} \quad \begin{cases}
        X^{(2)}_{2,1} = X^{(2)}_{2,2} \\
        \mu X^{(1)}_{2,1} + (1-\mu) X^{(1)}_{2,2} \geq \min\{X^{(1)}_{1,1}, X^{(1)}_{1,2}\}
    \end{cases} \\
    p = (0,\mu, 0, 1-\mu) \quad &\text{yields} \quad \begin{cases}
    X^{(1)}_{1,2} = X^{(1)}_{2,2} \\
    \mu X^{(2)}_{1,2} + (1-\mu)X^{(2)}_{2,2}\geq \min\{X^{(2)}_{1,1},X^{(2)}_{2,1}\} \end{cases} \\
    p = (\mu, 1-\mu, 0, 0) \quad &\text{yields} \quad \begin{cases}
        X^{(2)}_{1,1} = X^{(2)}_{1,2} \\
        \mu X^{(1)}_{1,1} + (1-\mu) X^{(1)}_{1,2} \geq \min\{X^{(1)}_{2,1}, X^{(1)}_{2,2}\}
    \end{cases} %\\
  %  p = (\mu, 0, 1-\mu, 0) \quad &\text{yields} \quad \eqref{eq:bdd_DE_2_player}
\end{align*}
\end{remark}

\begin{figure}[H]
\tdplotsetmaincoords{70}{50}
\begin{tikzpicture}[tdplot_main_coords, scale=4,
    vertex/.style={circle, fill=white, inner sep=1pt},
    label/.style={font=\small, text=black}
]

\coordinate (O) at (0,0,0);
\coordinate (A) at (1,0,0);
\coordinate (B) at (0,1,0);
\coordinate (C) at (0,0,1);
\coordinate (D) at (0,2/3,0);

\filldraw[fill=orange!35, draw=orange!70!black, opacity=.9]
    (O) -- (A) -- (B) -- cycle;

\filldraw[fill=orange!35, draw=orange!70!black, opacity=.9]
    (O) -- (A) -- (C) -- cycle;

\filldraw[fill=orange!35, draw=orange!70!black, opacity=.9]
    (O) -- (B) -- (C) -- cycle;

\filldraw[fill=orange!25, draw=orange!70!black, opacity=.9]
    (A) -- (B) -- (C) -- cycle;

\fill[red!60!black] (A) circle (0.5pt);
\fill[red!60!black] (B) circle (0.5pt);
\fill[blue!60!black] (C) circle (0.25pt);
\fill[red!60!black] (D) circle (0.5pt);

\draw[red!60!black, thick] 
plot[variable=\t, domain=0:1/3] ({0},{1-\t},{0});

\draw[gray, dotted, line width=0.5mm] 
plot[variable=\t, domain=1/3:1] ({0},{1-\t},{0});

\draw[blue!60!black,dashed,thick] 
plot[variable=\t, domain=0:1/3] ({0},{2*\t},{1-3*\t});

\node[label, above right] at (A) {$(0,1,0,0)$};
\node[label, right]       at (B) {$(0,0,1,0)$};
\node[label, above]       at (C) {$(0,0,0,1)$};
\node[label, above]       at (O) {$(1,0,0,0)$};
\node[label, below, red!60!black] at (D) {$(\frac{1}{3},0,\frac{2}{3},0)$};
\end{tikzpicture}
\caption{The probability simplex of \cref{ex:train}. The NE (red), Spohn variety without DE (gray), and DE (blue) are marked.}
\label{pic:train}
\end{figure}
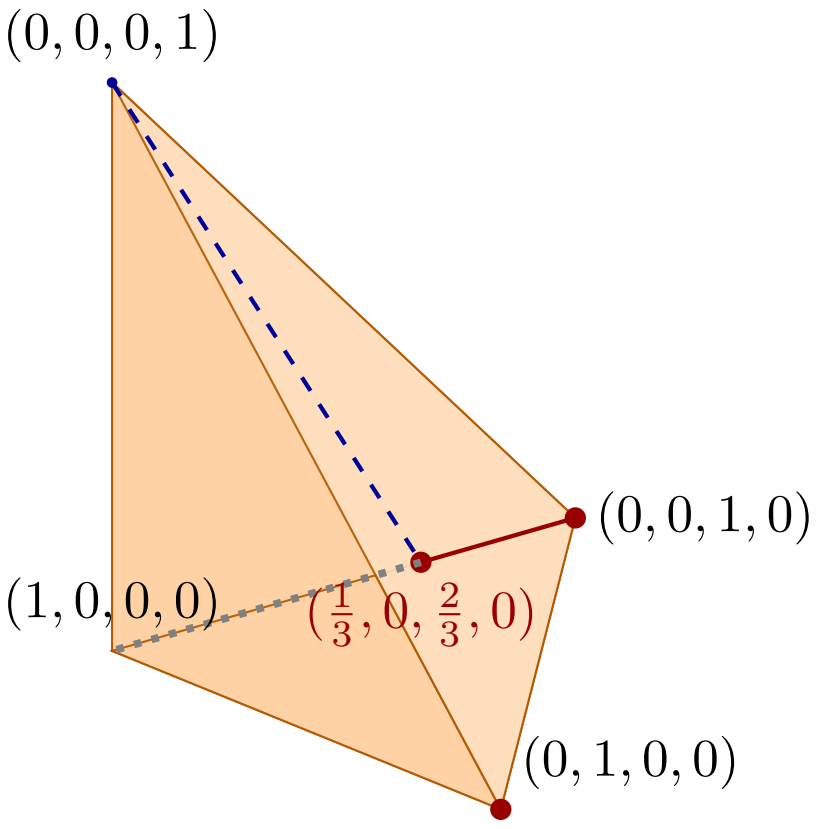

\begin{example}\label{ex:train}
    Consider the game given by the following table.
    \begin{figure}[H]
    \begin{tabular}{|c|c|}\hline
         $(0,-2)$ & $(1,0)$ \\ \hline
         $(0,1)$  & $(0,0)$ \\ \hline 
    \end{tabular}
    \end{figure}
    It has the NE
    \[ (0,1) \otimes (1,0),\quad (1,0) \otimes (0,1), \quad \text{and} \quad \left(q, 1-q\right) \otimes \left(1, 0\right) \text{ for }q\in\left[0,\frac{1}{3}\right].\]
    
    It also has the following DE, as illustrated in \cref{pic:train}. 
    \samepage{
    \begin{enumerate}
        \item $(0,1,0,0)$
        \item $(0,0,1,0)$ 
        \item $(q,0,1-q,0)$ for $q \in \left[0,\frac{1}{3}\right]$
        \item $(q,0,2q,1-3q)$ for $q \in \left[0,\frac{1}{3}\right]$
    \end{enumerate} }
  \newpage  
    This game has the interesting property that while the Spohn variety contains the whole edge between $(1,0,0,0)$ and $(0,0,1,0)$, only a part of this edge are DE.
\end{example}

We can generalize the result of \cref{thm:boundary-DE-two-player-binary-games} to the case of $n \times 2$-games.

\begin{theorem}[DE in $n \times 2$-games]\label{thm:DE-two-by-n-games}
Let $\gamma = (X^{(1)}, X^{(2)}) \in \Gamma$ be a $n\times 2$-game and let $p\in\Delta_{2n-1}$ be any strategy. Then $p$ is a DE if and only if 
\begin{equation*}
    \left\{\begin{array}{l}
          \forall s_i\in S_i,p(s_i)>0: \E^{(i)}(p)\ge \E_{s_i}^{(i)}(p) \iff  \forall s_i\in S_i,p(s_i)>0: \E^{(i)}(p)= \E_{s_i}^{(i)}(p)\\
          \forall s_i\in S_i,p(s_i)=0: \E^{(i)}(p)\ge \min\{X^{(i)}(s_i,s_{-i}): s_{-i}\in S_{-i}\}. \\
    \end{array}\right.
\end{equation*}
\end{theorem}

\begin{proof}
    ``$\implies$'': If $p$ is a DE, there exists a sequence $p^{(r)} \stackrel{r \to \infty}{\longrightarrow} p$ such that \eqref{eq:limDE_compact} holds. Notice the left-hand side of \eqref{eq:limDE_compact} converges to $\lim_{r\to\infty}\E^{(i)}(p^{(r)})=\E^{(i)}(p)$ by linearity of the limit. For the right-hand side consider first the case $p(s_i)>0$. Then also $\lim_{r\to\infty}\E^{(i)}_{s_i}(p^{(r)})=\E_{s_i}^{(i)}(p)$, showing the first inequalities. For the second case notice that $\E_{s_i}^{(i)}(p^{(r)})=\sum_{s_{-i}\in S_{-i}}X^{(i)}(s_i,s_{-i})p^{(r)}(s_{-i}\mid s_i)$ is a convex combination of the values $X^{(i)}(s_i,s_{-i})$. Therefore, $\E_{s_i}^{(i)}(p^{(r)})\geq \min\{X^{(i)}(s_i,s_{-i}): s_{-i}\in S_{-i}\}$ for all $r$. Using that inequalities are preserved under limits we attain the second kind of inequalities.

    ``$\impliedby$'': Consider the calculations above. Equivalence holds if we can construct a sequence $p^{(r)}$ such that the inequality $\lim_{r\to\infty}\E_{s_i}^{(i)}(p^{(r)})\ge \min\{X^{(i)}(s_i,s_{-i}): s_{-i}\in S_{-i}\}$ becomes an equality in the case of $p(s_i)=0$. So we need to prove that the equality can be obtained by choosing a suitable sequence. Due to the equivalence of \cref{thm:lexDE_limDE}, we can instead give a Popper measure that extends $p$.
    The equality $\E_{s_i}^{(i)}(P)= \min\{X^{(i)}(s_i,s_{-i}): s_{-i}\in S_{-i}\}$ is then equivalent to that $P(s_{-i}\mid s_i)>0$ implies $X^{(i)}(s_i,s_{-i})=\min\{X^{(i)}(s_i,s_{-i}): s_{-i}'\in S_{-i}\}$ given $p(s_i)=0$.
    
    For ease of notation we define $t_{s_i}$ to be an arbitrary fixed index in $S_{-i}$ such that $X^{(i)}(s_i,t_{s_i})=\min\{X^{(i)}(s_i,s_{-i}): s_{-i}\in S_{-i}\}$. It suffices to construct $P$ in a way such that $P(t_{s_i}\mid s_i)=1$. To achieve this we will define a complete lexicographic probability instead of a Popper measure by \cref{lem:lex_popper}. Then $P(t_{s_i}\mid s_i)=1$ is equivalent to $\deg(s_i,t_{s_i})<\deg(s_i,s_{-i})$ for any $s_{-i}\in S_{-i}$ with $s_{-i} \neq t_{s_i}$. Hence, the only condition for the lexicographic probability is $\lambda_0=p$ and some strict inequalities on the degrees of singletons with nonzero degree. The inequalities can be interpreted as a generating set of a strict preorder on $S$ which will be given at the end with 
    \[ s \prec s' \iff \deg_\lambda(s) < \deg_\lambda(s').\]
    Now we only have to construct a lexicographic probability with the desired properties. 
    For this we will interpret the strict preorder as a directed graph on domain $S$ where the given edges are from the given inequalities on the degrees. Now we only need to show that the graph is acyclic.
    
    Assume there is such a cycle, i.e., there is a chain $\deg(s_i,s_{-i})>\deg(s_i,t_{s_i})>\dots >\deg(s_i,s_{-i})$ with same starting as end point. Notice that as $\gamma$ is a two-player $n \times 2$-game, a singleton is just a pair $(i,j)\in [n]\times[2]$ and, under $p$, Player~2 has to choose at least one of the two strategies with a positive probability. Let $T$ be such a strategy and call the other one $T'$.
    % If both have positive probability, pick one and call it $T$ and the other one $T'$. 
    Notice that every singleton $(R,T) \in S$ with the strategy $T$ is either source, sink, or isolated. As strategy $T$ cannot be taken as $s_i$, the only option is $R=s_i$ which corresponds either to $\deg(T,R)$ being smaller than $\deg(T,R')$ or larger than $\deg(T,R')$ for every $R' \neq R$. Hence, no such singleton can be in the cycle. The only remaining edges are corresponding to $\deg(T',s_{-i})>\deg(T',t_{T'})$. These form a star graph which clearly does not contain any cycles. Contradiction!

    Hence, the strict preorder is actually a partial order. Thus, the %$\deg$ 
    degree can be chosen without any contradictions. This proves existence of a lexicographical probability satisfying the wanted equations $P(t_{s_i}\mid s_i)=1$. Therefore, $p$ is an DE.
\end{proof}

The proof of \cref{thm:boundary-DE-two-player-binary-games} does not generalize to games with more than two players or where all players have more than 2 strategies. This can be seen by the following example.

\begin{figure}[H]%[!tbp]
  \centering
  \begin{minipage}[b]{0.4\textwidth}
    \raggedleft
    \begin{tabular}{|c|c|c|}\hline
          $(0,0)$ & $(1,1)$ & $(1,1)$ \\\hline
          $(1,1)$ & $(1,0)$ & $(0,1)$ \\\hline
          $(1,1)$ & $(0,1)$ & $(1,0)$ \\\hline
    \end{tabular}
  \end{minipage}
  \hfill
  \begin{minipage}[b]{0.5\textwidth}
\[\begin{tikzcd}
	\bullet & \bullet & \bullet \\
	\bullet & \bullet & \bullet \\
	\bullet & \bullet & \bullet
	\arrow[from=2-2, to=2-1]
	\arrow[color={rgb,255:red,214;green,92;blue,92}, squiggly, from=2-2, to=2-3]
	\arrow[from=2-3, to=1-3]
	\arrow[color={rgb,255:red,214;green,92;blue,92}, squiggly, from=2-3, to=3-3]
	\arrow[curve={height=-12pt}, from=3-2, to=1-2]
	\arrow[color={rgb,255:red,214;green,92;blue,92}, squiggly, from=3-2, to=2-2]
	\arrow[curve={height=-12pt}, from=3-3, to=3-1]
	\arrow[color={rgb,255:red,214;green,92;blue,92}, squiggly, from=3-3, to=3-2]
\end{tikzcd}\]
    \end{minipage}
    \caption{Payoff matrices of a $3 \times 3$-game which is a counterexample for \cref{thm:DE-two-by-n-games} for $p=(1,0,\dots,0)$. Following the construction of the proof of \cref{thm:boundary-DE-two-player-binary-games}, we illustrate the corresponding directed graph. The nodes correspond to pure strategies and the arcs to the conditions $\deg_\lambda(s_i,t_{s_i})<\deg_\lambda(s_i,s_{-i})$. The induced cycle is marked with red squiggly arrows.}
    \label{fig:counter_cycle}
\end{figure}
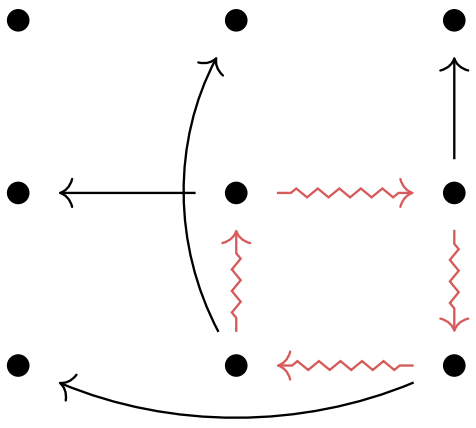

\begin{example}
    Consider the game given by \cref{fig:counter_cycle}. The relation $\prec$ constructed in the proof of \cref{thm:boundary-DE-two-player-binary-games} would yield a directed graph depicted in \cref{fig:counter_cycle}. This directed graph contains a directed cycle, meaning we cannot extend it to an order.
\end{example}

Note that in \cref{thm:DE-two-by-n-games}, the assumption on the format of the game is only needed in one direction of the proof. Therefore, we can deduce the following necessary condition for DE, which was already observed in \cite[Proposition~2]{spohn2025}.

\begin{corollary}[Necessary condition for DE in arbitrary games]\label{thm:nes-cond-DE}
Let $\gamma \in \Gamma$ be a game and let $p\in\Delta(S)$ be any strategy. If $p$ is a DE then
\begin{equation*}
    \begin{cases}
        \forall s_i\in S_i,p(s_i)>0: \E^{(i)}(p)\ge \E_{s_i}^{(i)}(p) \iff  \forall s_i\in S_i,p(s_i)>0: \E^{(i)}(p)= \E_{s_i}^{(i)}(p)\\
        \forall s_i\in S_i,p(s_i)=0: \E^{(i)}(p)\ge \min\{X^{(i)}(s_i,s_{-i}): s_{-i}\in S_{-i}\}.
    \end{cases}
\end{equation*}
\end{corollary}

\section{DE dominating NE in \texorpdfstring{$2\times 2$}{2x2}-games}\label{sec:2x2}

The notion of DE is motivated by deficiencies of NE, which may yield suboptimal outcomes. It is therefore natural to ask in which cases these deficiencies are resolved, or at least improved upon, by DE. In this section we identify games where every NE is dominated by some DE.

To ease calculations, we will focus on $2 \times 2$-games. 
The Prisoner's Dilemma (\cref{ex:prisoners_dilemma}) is a classical example of the behavior we are looking for.
In \cite[Proposition~2.7]{EllipticCurvesGame2025}, it was proven that in a Prisoner's dilemma-type $2\times 2$-game there are infinitely many totally mixed DE Pareto-dominating the unique NE.
Furthermore, they develop a method to check whether there exists a totally mixed dependency equilibria Pareto-dominating the unique totally mixed NE \cite[Remark~2.8]{EllipticCurvesGame2025}. We extend those results and identify all $2\times 2$-games where there exists a dependency equilibrium Pareto-dominating \emph{all} Nash equilibria. 

We introduce a class of `almost' generic games that we call \emph{strategy differentiating} (\cref{def:strategy-differentiating-games}) and we show that the \emph{Prisoner's Dilemma Family} (PDF) of games gives one of the classes where a proper DE Pareto-dominates all NE. The main result of this section is the following.
\begin{theorem*}[\cref{theorem:classification-of-dominating-DE}]
    Let $\gamma$ be a $2 \times 2$ strategy differentiating game. Then $\gamma$ has a DE $p$ which dominates all NE of $\gamma$ if and only if one of the following conditions apply.
    \begin{enumerate}
        \item $\gamma$ is part of the PDF;
        \item the conditions of \cref{lem:no-bound-NE} apply.
    \end{enumerate}
    In particular, $p$ can be chosen to be a pure strategy.
\end{theorem*}

After introducing the relevant definitions, the section is devoted to exploring the various cases that can arise, leading to the proof of the main theorem.

\begin{definition}\label{def:strategy-differentiating-games}
    A game $\gamma \in \Gamma$ is called \emph{strategy differentiating} if for all $i \in I$ the values $X^{(i)}(s)$, for $s \in S$, are all distinct.
\end{definition}

The restriction to strategy differentiating games seems to be a natural assumption, and already appears in classic game theory literature \cite{Topology2x2Games2006}. This notion models the games where, no matter the selection of strategies of the other players, a given player always has a preferred strategy. From an algebraic standpoint, this also has advantageous non-degeneracy properties. However, when possible, we will state the results for arbitrary games.

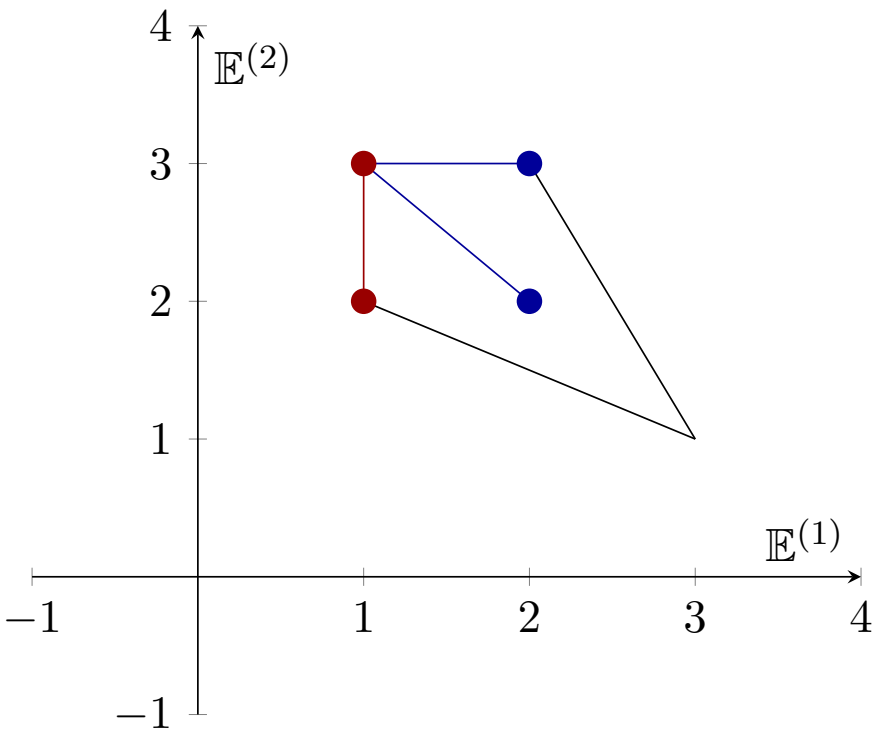
\begin{figure}[H]
    \centering
\begin{tikzpicture}[scale=0.8]
    \begin{axis}[
        axis lines = middle,
        xmin=-1, xmax=4,
        ymin=-1, ymax=4,
        xtick distance=1,
        ytick distance=1,
        xlabel={$\E^{(1)}$},
        ylabel={$\E^{(2)}$}
    ]
        \draw (2,3) -- (3,1);
        \draw (3,1) -- (1,2);
    
        \draw[color=blue!60!black] (1,3) -- (2,3);
        \draw[color=blue!60!black] (1,3) -- (2,2);
        \draw[color=red!60!black]  (1,2) -- (1,3);
    
        \fill[red!60!black] (1,2) circle (3pt);
        \fill[red!60!black] (1,3) circle (3pt);
        \fill[blue!60!black] (2,3) circle (3pt); 
        \fill[blue!60!black] (2,2) circle (3pt); 
    \end{axis}
\end{tikzpicture}
    \caption{The payoff diagram for the game described in \cref{ex:weird}. The NE are marked in red, and the proper DE are marked in blue.}
    \label{fig:weird_payoff}
\end{figure}

\begin{example}\label{ex:weird}
    To illustrate this point, consider the game given by the the following payoff matrices.
    \begin{figure}[H]
    \begin{tabular}{|c|c|}\hline
         $(1,3)$ & $(2,3)$ \\ \hline
         $(1,2)$ & $(3,1)$ \\ \hline
    \end{tabular}
    \end{figure}
    The respective payoff regions are displayed in \cref{fig:weird_payoff}. This game has 2 pure NE neither of which are Pareto-optimal. Although this example behaves the way we are interested in, i.e., there exist some DE which Pareto-dominates all NE, this game has a infinite amount of NE, making a systematic algebraic study challenging.
\end{example}

\begin{figure}
    \tdplotsetmaincoords{70}{50}
\subfloat[Probability simplex.]{
\begin{tikzpicture}[tdplot_main_coords,
    scale=4,
    vertex/.style={circle, fill=white, inner sep=1pt},
    label/.style={font=\small, text=black}
]

\coordinate (O) at (0,0,0);
\coordinate (A) at (1,0,0);
\coordinate (B) at (0,1,0);
\coordinate (C) at (0,0,1);

\coordinate (P1) at (1/3, 0, 1/3);
\coordinate (P2) at (0.125, 0.125, 0.375);

\coordinate (Q1) at (0, 1/3, 1/3);

\filldraw[fill=orange!35, draw=orange!70!black, opacity=.9]
    (O) -- (A) -- (B) -- cycle;

\filldraw[fill=orange!35, draw=orange!70!black, opacity=.9]
    (O) -- (A) -- (C) -- cycle;

\filldraw[fill=orange!35, draw=orange!70!black, opacity=.9]
    (O) -- (B) -- (C) -- cycle;

\filldraw[fill=orange!25, draw=orange!70!black, opacity=.9]
    (A) -- (B) -- (C) -- cycle;

\fill[blue!60!black] (C) circle (0.25pt);
\fill[red!60!black] (O) circle (0.5pt);

\draw[blue!60!black, dashed, thick] 
    plot[variable=\t, domain=0:6-sqrt(35)]
    ({\t},{\t},{(1-sqrt(\t^2-12*\t+1))/(2)});

\draw[blue!60!black, dashed, thick] 
    plot[variable=\t, domain=0:6-sqrt(35)]
    ({\t},{\t},{(1+sqrt(\t^2-12*\t+1))/(2)});

\node[label, above right] at (A) {$(0,1,0,0)$};
\node[label, above]       at (B) {$(0,0,1,0)$};
\node[label, above]       at (C) {$(0,0,0,1)$};
\node[label, above]       at (O) {$(1,0,0,0)$};

\end{tikzpicture}}
\subfloat[Payoff region. The Pareto optimal strategies are emphasized.]{
\begin{tikzpicture}[scale = 0.8]
    \begin{axis}[
        axis lines = middle,
        xmin=-5, xmax=1.5,
        ymin=-5, ymax=1,
        xtick distance=1,
        ytick distance=1,
        xlabel={$\E^{(1)}$},
        ylabel={$\E^{(2)}$}
    ]
        \draw (-5,0) -- (-4,-4);
        \draw (-4,-4) -- (0,-5);
    
        \draw[color=blue!60!black, dashed] (-4,-4) -- (-3,-3);

        \draw[purple, thick] (-5,0) -- (0,-5);
        \node[purple] at (-1.8,-1.8) {$\begin{array}{c} \text{\textbf{Pareto}} \\ \text{\textbf{optimal}} \end{array}$};
    
        \fill[red!60!black] (-4,-4) circle (3pt);
        \fill[blue!60!black] (-3,-3) circle (3pt); 
    \end{axis}
\end{tikzpicture}}
    \caption{Probability simplex and corresponding payoff region of the ``adapted'' Prisoners Dilemma (\cref{ex:adapted_prisoners_dilemma}). The unique NE is red and the DE are blue.}
    \label{fig:ad_pl_simplex}
\end{figure}
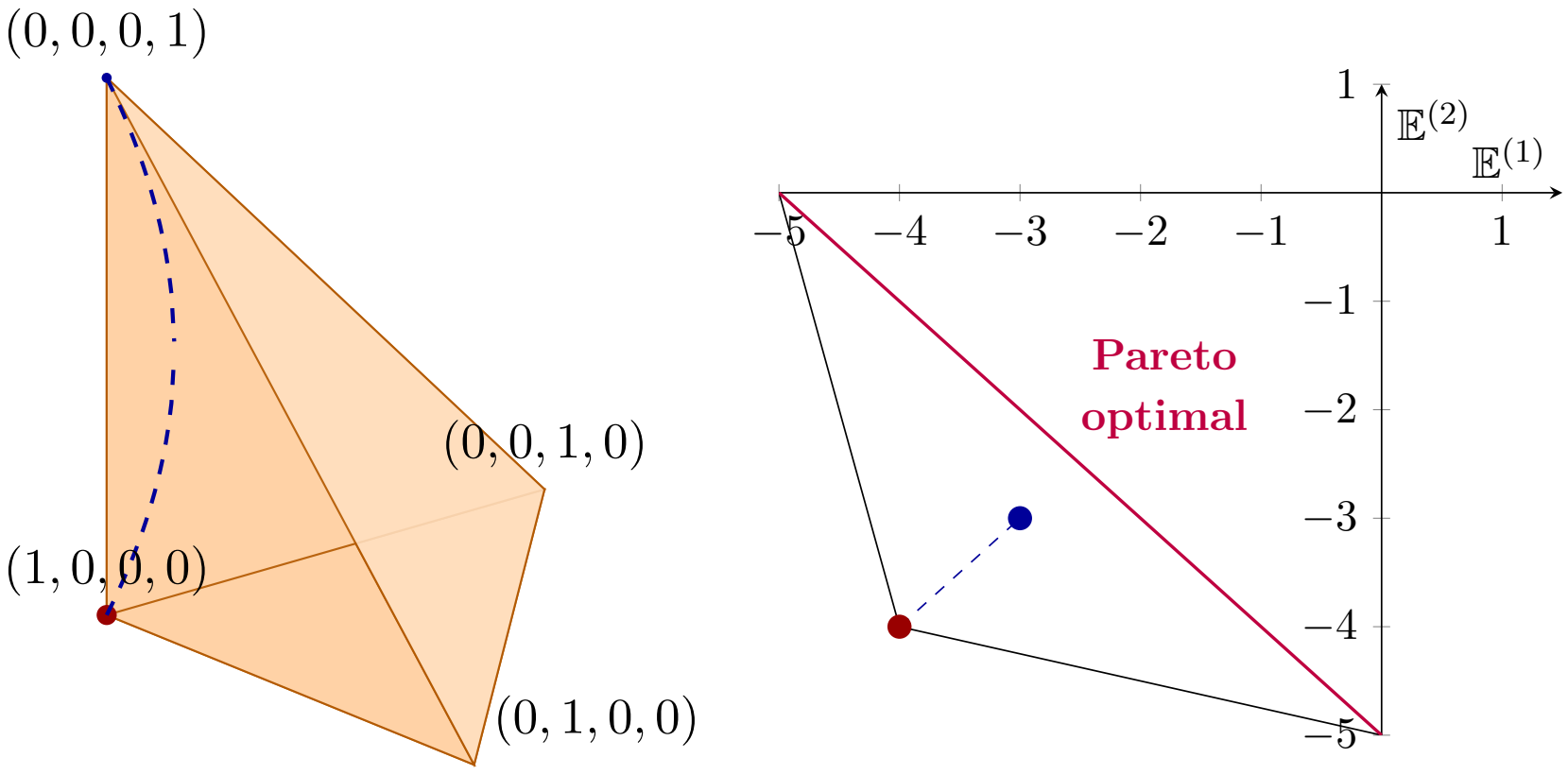

\begin{example}\label{ex:adapted_prisoners_dilemma}
    Although we know that all NE are DE, 
    %(\cref{cor:NE_DE}),
    there are still $2 \times 2$-games for which no Pareto-optimal DE can be found. One such example is given by the following payoff matrices. 
    \begin{figure}[H]
    \begin{tabular}{|c|c|c|}\hline
                    & Silent & Testify  \\\hline
        Silent   & $(-3,-3)$ & $(-5,0)$ \\\hline
        Testify  & $(0,-5)$ & $(-4,-4)$ \\\hline
    \end{tabular}
    \end{figure}
    The corresponding probability simplex and payoff region are illustrated in \cref{fig:ad_pl_simplex}. The game can be thought of as an \enquote{adapted} version of prisoner's dilemma. In this game, the pure strategy that both players stay silent still Pareto-dominates the unique NE that both players testify and is a DE. However, by increasing the punishment in the case where only one of the players testifies, this DE is not Pareto-optimal anymore.  
\end{example}

We will now resume our study of $2 \times 2$-games. We will utilize the well-known fact \cite{Topology2x2Games2006, olcina1994introspection} that every $2\times 2$ strategy differentiating game has either
\begin{enumerate}
    \item exactly 2 pure NE (and exactly one totally mixed NE);
    \item exactly 1 pure NE;
    \item no pure and exactly one totally mixed NE 
\end{enumerate}
and no other NE.

\subsection*{Games with 2 pure NE} This case is handled by the fact that in these games there already exists a Pareto-optimal NE. Therefore, no DE could possibly dominate all NE.

\begin{lemma}\label{lem:2pureNE}
    If a strategy differentiating $2\times 2$-game has exactly 2 pure NE, then one of them is Pareto-optimal.
\end{lemma}

\begin{proof}
    There is a player $i \in I$ such that for both strategies $s_i \in S_i$ there exists a pure NE $p$ with $p(s_i) = 1$. Therefore,
    \[ \max\{X^{(i)}(s) : p(s) =1  \text{ for $p$ NE}\} = \max \{X^{(i)}(s) : s \in S\}.\]
    So there exists a strategy $s'$ with a pure NE with $p(s') = 1$ and 
    \[ X^{(i)}(s') = \max \{ X^{(i)}(s) : s \in S \}.\]
    As the $2\times 2$-game is strategy differentiating, $p$ is a NE which is Pareto-optimal.
\end{proof}

\subsection*{Games with 1 pure NE}

The case that there is exactly $1$ pure NE is more interesting. An example of those games is the Prisoner's dilemma (\cref{ex:prisoners_dilemma}). We introduce a well-know generalization of the Prisoner's dilemma which characterizes exactly when there exists a DE which dominates all NE. 

\begin{definition}[Section~5.3.1 in \cite{Topology2x2Games2006}]\label{def:pdf}
    The set of all strategy differentiating $2 \times 2$-games with exactly one pure NE which is not Pareto-optimal among the pure strategies is called \emph{Prisoner's dilemma family} (PDF).
\end{definition}

In fact, if we know that there is only 1 pure NE in a strategy differentiating $2 \times 2$-game, then this NE is the unique NE of the whole game. A DE which dominates all NE of the game, therefore only has to dominate this 1 pure NE.

\begin{lemma}\label{lem:PDF_dom}
    Every game in the PDF has a DE that Pareto-dominates all NE.
\end{lemma}

\begin{proof}
    By the definition of PDF (\cref{def:pdf}), there exists a pure NE $p$, which is unique.
    %by \cref{lem:1-pure-NE-0-tmNE}. 
    Also, there exists a pure strategy $p'$ dominating $p$. By \cref{cor:NE_DE}, $p$ is a DE. Then the condition of \cref{lem:DE_vertex_dom} are fulfilled, so $p'$ is a DE. Hence, $p'$ is a dependency equilibrium Pareto-dominating all NE.
\end{proof}

We now want to prove the converse of \cref{lem:PDF_dom} that strategy differentiating $2\times 2$-games with 1 pure NE outside the PDF do not have a DE dominating all NE. For this we will need the following lemmata. 

\begin{definition}\label{def:completely_dominated}
    For a player $i \in I$ a strategy $s_i \in S_i$ is called \emph{completely dominating} if
    \[ X^{(i)}(s_i,s_{-i}) > X^{(i)}(s_i',s_{-i}')\]
    for all $s_i' \in S_i$ with $s_i' \neq s_i$ and all $s_{-i}, s_{-i}' \in S_{-i}$.
\end{definition}

\begin{definition}\label{def:almost_completely_dominated}
    For a player $i \in I$ a strategy $s_i \in S_i$ is called \emph{almost completely dominating} if
    \[ X^{(i)}(s_i,s_{-i}) \ge X^{(i)}(s_i',s_{-i}')\]
    for all $s_i' \in S_i$ and all $s_{-i}, s_{-i}' \in S_{-i}$ and equality does not always hold.
\end{definition}

\begin{lemma}\label{lem:completely-dominant}
    Let $\gamma\in \Gamma$ be a game with a DE $p$. If Player~$i$ has a completely dominating strategy $s_i$, then $p(s_i)=1$. 
\end{lemma}

\begin{proof}
    Let $P$ be the corresponding Popper measure extending $p$. Assume there exists $s_i'\in S_i$ with $p(s_i')> 0$ and $s_i'\neq s_i$. Then, by \cref{def:lexDE}
    and \cref{def:completely_dominated}
    \begin{align*}
        \E^{(i)}_{s_i'}(P)&\ge \E^{(i)}_{s_i}(P)\ge \min\{X^{(i)}(s_i,s_{-i}) : s_{-i} \in S_{-i}\} \\
        &>\max\{ X^{(i)}(s_i',s_{-i}) : s_{-i} \in S_{-i}\}\ge \E^{(i)}_{s_i'}(P),
    \end{align*}
    which is a contradiction.
    Hence, as $\sum_{s_i'\in S_i}p(s_i')=1$ and $p(s_i')=0$ for $s_i'\neq s_i$, we must have $p(s_i)=1$.
\end{proof}

\begin{lemma}\label{lem:almost-completely-dominant}
    Let $\gamma\in \Gamma$ be a game with a DE $p$. If Player~$i$ has an almost completely dominating strategy $s_i$, then $p$ is on the boundary of $\Delta(S)$.
\end{lemma}

\begin{proof}
    Assume that $p$ is in the interior of the probability simplex. Then all marginals have positive probability. Then, for all $s_i'\in S_i$ with $s_i'\neq s_i$ by \cref{def:lexDE}
    and \cref{def:almost_completely_dominated}
    \begin{align*}
      \E^{(i)}_{s_i'}(p) &=\E^{(i)}_{s_i}(p)\ge \min\{X^{(i)}(s_i,s_{-i}) : s_{-i} \in S_{-i} \} \\
      &\ge \max\{ X^{(i)}(s_i',s_{-i}) : s_{-i} \in S_{-i} \}\ge \E^{(i)}_{s_i'}(p),  
    \end{align*}
    so equality must hold. 
    
    Since $p$ is in the interior of the probability simplex, the conditional probabilities $p(s_{-i}\mid s_i)$ and $p(s_{-i}\mid s_i')$ for $s_{-i} \in S_{-i}$ are also nonzero. 
    By the definition of $\E^{(i)}_{s_i}(p)$ as a weighted sum of $X^{(i)}(s_i, s_{-i})$ with nonzero coefficients, the equality above implies that $X^{(i)}(s_i, s_{-i}) = X^{(i)}(s_i, s_{-i}')$ for all $s_{-i}, s'_{-i} \in S_{-i}$. The same holds for the $s_i'$ and with the minimum and maximum in the inequality above coinciding, this implies that the payoff tensor for player $i$ is constant, violating our assumption.
\end{proof}

\begin{lemma}\label{lem:1pNE_vertex_optimal}
    If a $2\times 2$-game has exactly one pure NE which is not Pareto-optimal and is not Pareto-dominated by any vertex, then all DE lie on the boundary. Moreover, the pure NE is not Pareto-dominated by any DE.
\end{lemma}

\begin{proof}
    Without loss of generality, let $p = (1,0,0,0)$ be the unique pure NE. By the assumptions we know the following inequalities to be true
    \begin{align*}
        \text{$p$ is a NE:} && X^{(1)}(1,1)\ge X^{(1)}(2,1)&, X^{(2)}(1,1) \ge X^{(2)}(1,2) \\
        \text{$p$ is the only pure NE:} && X^{(1)}(1,2) > X^{(1)}(2,2) &\text{ or } X^{(2)}(2,1) > X^{(2)}(2,2)
    \end{align*}
    Moreover, since $p$ is not Pareto-optimal both $X^{(1)}(1,1)$ and $X^{(2)}(1,1)$ cannot be the maximal entries in their respective payoff matrices.
    
     Moreover, again without loss of generality, assume that $X^{(1)}(1,2)> X^{(1)}(2,2)$. In this case, if we would have $X^{(1)}(1,1) \ge X^{(1)}(1,2)$, then $X^{(1)}(1,1)$ would be the maximal entry of $X^{(1)}$ which contradicts the fact that $p$ is not Pareto-optimal. That is why $X^{(1)}(1,2) > X^{(1)}(1,1)$ and $X^{(1)}(1,2)$ is the maximal value of $X^{(1)}$.

    \textbf{Case~1: $X^{(1)}(1,1) > X^{(1)}(2,2)$.} We notice that all the following inequalities hold true.
    \begin{align*}
        X^{(1)}(1,1) \ge X^{(1)}(2,1),&\quad X^{(1)}(1,1) > X^{(1)}(2,2) \\
        X^{(1)}(1,2) > X^{(1)}(2,1),&\quad X^{(1)}(1,2) > X^{(1)}(2,2)
    \end{align*}
    Therefore, Strategy~$1$ is almost completely dominating for Player~$1$. The claim now follows from \cref{lem:almost-completely-dominant}.

    Now assume there exists a DE $p'$ Pareto-dominating the NE $(1,0,0,0)$. Clearly, $p'_{2,2}=0$ as otherwise $p'$ is not a DE or the expected payoff for Player~$1$ is strictly lower than for the NE.

    If $p'_{1,2}=0$ then the DE is of the form $(q,0,1-q,0)$ and lies on the edge between the vertices $(1,0,0,0)$ and $(0,0,1,0)$. Since $(0,0,1,0)$ does not Pareto-dominate $(1,0,0,0)$, this is also true for the whole edge which includes $p'$. Contradiction!

    If $p'_{1,2}>0$, then $p'_{2,1}=0$ follows as otherwise $\E^{(1)}_{1+}(p')>\E^{(1)}_{2+}(p')$ while $p(2+)>0$. Hence, again $p'$ is contained in an edge between two vertices where one of them is $(1,0,0,0)$. So again $p'$ can not Pareto-dominate the NE, a contradiction.

    \textbf{Case~2: $X^{(1)}(2,2) \ge X^{(1)}(1,1)$.} In this case we have
    \[ X^{(1)}(1,2) > X^{(1)}(2,2) \ge X^{(1)}(1,1) \ge X^{(1)}(2,1).\]
    Since $p$ is not Pareto-dominated, we must have $X^{(2)}(2,2) \le X^{(2)}(1,1)$. With the other inequalities and the fact that $X^{(2)}(1,1)$ is not the maximal entry, we conclude that
    \[ X^{(2)}(2,1) > X^{(2)}(1,1) \ge \max \{ X^{(2)}(1,2), X^{(2)}(2,2) \}.\]
    Therefore, Strategy~$2$ is almost completely dominating for Player~$2$ and the claim follows again from \cref{lem:almost-completely-dominant}.

    Now assume there exists a DE $p'$ Pareto-dominating the NE $(1,0,0,0)$.
    
    If $p'_{2,1}>0$, then $\E^{(2)}_{+2}(p')< \E^{(2)}_{+1}(p')$ which implies $p'(+2)=0$, i.e., $p'_{1,2}=p'_{2,2}=0$. Again $p'$ must be on an edge of the probability simplex containing the NE. Hence, $p'$ cannot Pareto-dominate the NE, a contradiction. 

    If $p'_{2,1}=0$: We consider the following cases.\\
    If $p'_{1,2}=0$ or $p'_{2,2}=0$, then again $p'$ would lie on an edge containing the NE, which contradicts it Pareto-dominating the NE.\\
    If $p'_{1,2},p'_{2,2}>0$ then by definition of DE, $\E^{(2)}_{+2}(p')\ge \E^{(2)}_{+1}(P')$ which implies $X^{(2)}(1,1)=X^{(2)}(1,2)=X^{(2)}(2,2)$. However, then $(0,1,0,0)$ is a NE as $X^{(1)}(1,2)\ge X^{(1)}(2,2)$ and $X^{(2)}(1,2)\ge X^{(2)}(1,1)$, contradicting that there is only one vertex NE. 
    
    The proof for if
    $X^{(2)}(2,1)>X^{(2)}(2,2)$ follows analogously by exchanging Player~$1$ with Player~$2$.
\end{proof} 

\subsection*{Games with no pure NE}

This leaves the case that the game has no pure NE but one totally mixed NE. Note that ineed, the NE has to be totally mixed, since by Theorem
\ref{thm:boundary-DE-two-player-binary-games} it cannot be a DE otherwise.

%We first will consider the subcase that the game does not even have a boundary NE. An example of this class is given in the following.

\begin{figure}[H]%[!tbp]
  \centering
  \subfloat[Probability simplex]{\includegraphics[width=0.5\textwidth]{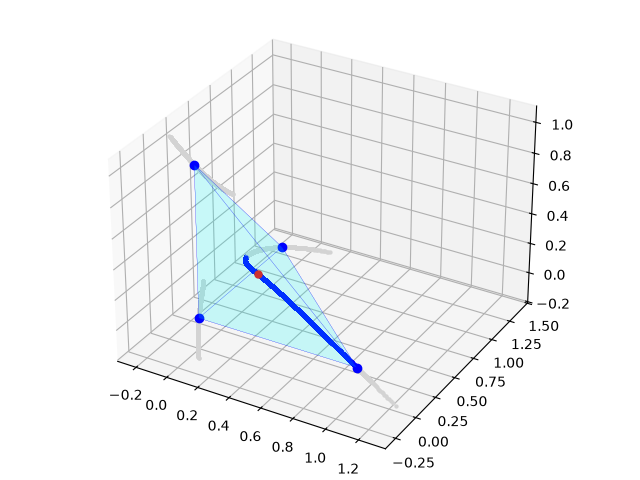}}
  \subfloat[Payoff region]{\includegraphics[width=0.4\textwidth]{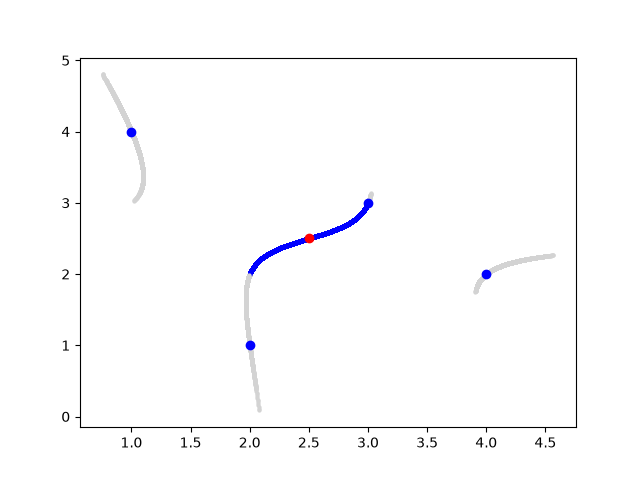}}
  \caption{Probability simplex and corresponding payoff region of the game described in \cref{ex:tm_dominated}. The intersection of the Spohn variety with the probability simplex is marked blue. The Spohn variety outside the simplex is gray. The unique totally mixed NE is red.}
  \label{fig:tm_dom}
\end{figure}

\begin{example}\label{ex:tm_dominated}
    Consider the game given by the following payoff matrices.
    \begin{figure}[H]
    \centering
    \begin{tabular}{|c|c|}\hline
        (3,3) & (2,1) \\ \hline
        (4,2) & (1,4) \\ \hline
    \end{tabular}
    \end{figure}
    It is visualized in \cref{fig:tm_dom}. This game has no pure NE and the unique totally mixed NE is given by $p = \left(\frac{1}{2},\frac{1}{2}\right) \otimes\left(\frac{1}{2},\frac{1}{2}\right)$ with an expected payoff off $(2.5,2.5)$. Hence, the vertex DE $p = (1,0,0,0)$ Pareto-dominates the NE.
\end{example}

\begin{lemma}\label{lem:no-bound-NE}
    Let $\gamma$ be a $2 \times 2$-game with no boundary NE. Then the unique totally mixed NE is Pareto-dominated by a vertex if and only if one of the following conditions hold.
    \begin{enumerate}
        \item $X^{(1)}_{1,1}-X^{(1)}_{1,2} \geq 0$ and $X^{(2)}_{1,1}-X^{(2)}_{2,1} \geq 0$ (not both equal)
        \item $X^{(1)}_{2,1}-X^{(1)}_{2,2} \leq 0$ and $X^{(2)}_{1,2}-X^{(2)}_{2,2} \leq 0$ (not both equal)
        \item $X^{(1)}_{1,1}-X^{(1)}_{1,2} \leq 0$ and $X^{(2)}_{1,2}-X^{(2)}_{2,2} \geq 0$ (not both equal)
        \item $X^{(1)}_{2,1}-X^{(1)}_{2,2} \geq 0$ and $X^{(2)}_{1,1}-X^{(2)}_{2,1} \leq 0$ (not both equal)
    \end{enumerate}
\end{lemma}

\begin{proof}
    Let the totally mixed NE be of the form $p= (r,1-r)\otimes (q,1-q)$ with $r,q,1-r,1-q\in (0,1)$.
    
    For the first case, the vertex $(1,0)\otimes (1,0)$ Pareto-dominates the totally mixed NE if and only if the following inequalities are true (and not both equal).
    \begin{align*}
        X^{(1)}_{1,1}\ge \E^{(1)}(p)=\E^{(1)}_{1+}(p)=qX^{(1)}_{1,1}+(1-q)X^{(1)}_{1,2} \iff X^{(1)}_{1,1}\ge X^{(1)}_{1,2}\\
        X^{(2)}_{1,1}\ge \E^{(2)}(p)=\E^{(2)}_{+1}(p)=rX^{(2)}_{1,1}+(1-r)X^{(2)}_{2,1} \iff X^{(2)}_{1,1}\ge X^{(2)}_{2,1}
    \end{align*}
    The other cases are analogous.
\end{proof}

In a strategy differentiating game without pure NE, there cannot be NE on the boundary. This leaves identifying the cases where the vertices do not Pareto-dominate the totally mixed NE.

\begin{figure}[H]%[!tbp]
  \centering
  \subfloat[Probability simplex.]{\includegraphics[width=0.5\textwidth]{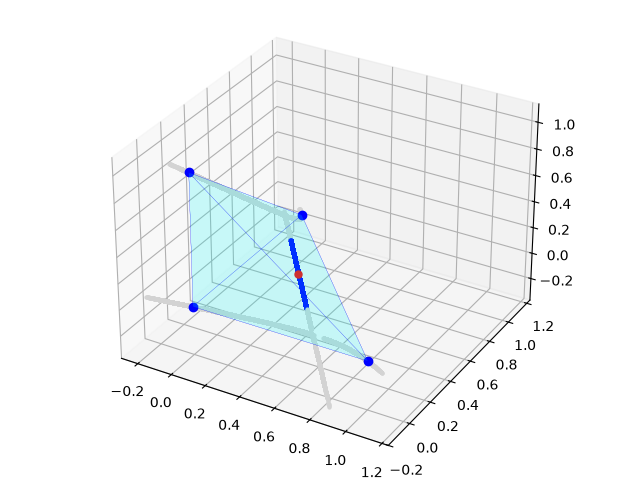}}
  \subfloat[Payoff region.]{\includegraphics[width=0.4\textwidth]{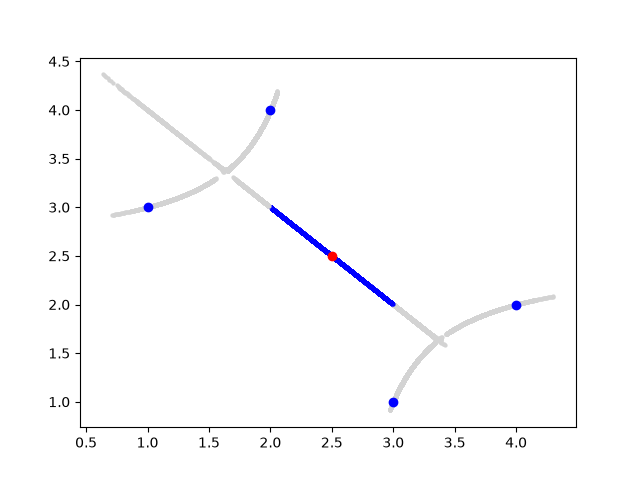}}
  \caption{Probability simplex and corresponding payoff region of the game described in \cref{ex:tm_undom}. The intersection of the Spohn variety with the probability simplex is marked blue. The Spohn variety outside the simplex is gray. The unique totally mixed NE is red.}
  \label{fig:tm_undom}
\end{figure}

\begin{example}\label{ex:tm_undom}
    Consider the game given by the following payoff matrices.
    \begin{figure}[H]
    \begin{tabular}{|c|c|}\hline
        (1,3) & (4,2) \\ \hline
        (3,1) & (2,4) \\ \hline
    \end{tabular}
    \end{figure}
    The probability simplex and the corresponding payoff region are illustrated in \cref{fig:tm_undom}. This game has no pure NE and the unique totally mixed NE is given by $p = \left(\frac{3}{4},\frac{1}{4}\right)\otimes\left(\frac{1}{2},\frac{1}{2}\right)$ and has expected value $(2.5,2.5)$. No vertex Pareto-dominates this NE and neither does any DE of the game.
\end{example}

\begin{lemma}\label{lem:no_pure_only_vertex}
     If a $2\times 2$ strategy differentiating game has a unique totally mixed NE which is not Pareto-dominated by any vertex,
     then the NE is not Pareto-dominated by any DE.
\end{lemma}

\begin{proof}
    By \cref{lem:no-bound-NE}, we have all the following. 
    \begin{align}
         X^{(1)}_{1,1}-X^{(1)}_{1,2} <0 \text{ or } X^{(2)}_{1,1}-X^{(2)}_{2,1} <0\label{e:tmnodom_1} \\
         X^{(1)}_{2,1}-X^{(1)}_{2,2} >0 \text{ or } X^{(2)}_{1,2}-X^{(2)}_{2,2} >0\notag \\
        X^{(1)}_{1,1}-X^{(1)}_{1,2} >0 \text{ or } X^{(2)}_{1,2}-X^{(2)}_{2,2} < 0\notag \\
         X^{(1)}_{2,1}-X^{(1)}_{2,2} <0 \text{ or } X^{(2)}_{1,1}-X^{(2)}_{2,1} > 0\notag
    \end{align}
    Without loss of generality. assume that $X^{(1)}_{1,1}-X^{(1)}_{1,2}<0$.
    If $X^{(1)}_{1,1}-X^{(1)}_{1,2}>0$ the proof is analogous by exchanging Player~1 with Player~2.
    From the assumption it follows that $X^{(2)}_{1,2}-X^{(2)}_{2,2} < 0, X^{(1)}_{2,1}-X^{(1)}_{2,2} >0$, and $X^{(2)}_{1,1}-X^{(2)}_{2,1} > 0$.

    Also, since there exists no boundary NE it follows that $X^{(1)}_{1,1} < X^{(1)}_{2,1}$, $X^{(1)}_{1,2} > X^{(1)}_{2,2}$, $X^{(2)}_{1,1} > X^{(2)}_{1,2}$, and $X^{(2)}_{2,1} < X^{(2)}_{2,2}$. Those inequalities are equivalent to
    \begin{align*}
        \max\{X_{1,1}^{(1)},X_{2,2}^{(1)}\}&<  \min\{X_{1,2}^{(1)},X_{2,1}^{(1)}\} \\
        \max\{X_{1,2}^{(2)},X_{2,1}^{(2)}\}&<  \min\{X_{1,1}^{(2)},X_{2,2}^{(2)}\} .
    \end{align*}

    Let $\tilde{p}=(q,1-q)\otimes (r,1-r)$ be the totally mixed NE. Solving for $q$ and $r$ yields
    \begin{align*}
        q&=\frac{X_{2,2}^{(2)}-X_{2,1}^{(2)}}{X_{1,1}^{(2)}-X_{2,1}^{(2)}+X_{2,2}^{(2)}-X_{1,2}^{(1)}} \\
        r&=\frac{X_{2,2}^{(1)}-X_{1,2}^{(1)}}{X_{1,1}^{(1)}-X_{1,2}^{(1)}+X_{2,2}^{(1)}-X_{2,1}^{(1)}}.
    \end{align*}

    Now assume that $p$ is a DE where for both players the expected payoff is at least as good as in $\tilde{p}$. By \cref{thm:boundary-DE-two-player-binary-games}, we know that no marginal vanishes. As $p$ is a DE, it lies on the Spohn variety (\cref{def:spohn_variety}). So $p=(p_{11},p_{21},p_{12},p_{22})$ satisfies the equations
    \begin{align*}
        0 &= p_{11}p_{21}(X^{(1)}_{1,1}-X^{(1)}_{2,1})+p_{11}p_{22}(X^{(1)}_{1,1}-X^{(1)}_{2,2}) 
        %\\ &\quad
        +p_{12}p_{21}(X^{(1)}_{1,2}-X^{(1)}_{2,1})+p_{12}p_{22}(X^{(1)}_{1,2}-X^{(1)}_{2,2}) \\
        0 &= p_{11}p_{12}(X^{(2)}_{1,1}-X^{(2)}_{1,2})+p_{11}p_{22}(X^{(2)}_{1,1}-X^{(2)}_{2,2})
        %\\ &\quad
        +p_{21}p_{12}(X^{(2)}_{2,1}-X^{(2)}_{1,2})+p_{21}p_{22}(X^{(2)}_{2,1}-X^{(2)}_{2,2}).
    \end{align*}
    
    By our assumptions we have that 
    \[\E^{(1)}(p)\ge \E^{(1)}(\tilde{p})\text{ and }\E^{(2)}(p)\ge \E^{(2)}(\tilde{p}). \]
    The first inequality yields
%    \begin{align*}
%        &\E^{(1)}(p)\ge \E^{(1)}(\tilde{p})\\
 %       \iff &\E^{(1)}_{1+}(p)\ge\E^{(1)}_{1+}(\tilde{p})\\
 %       \iff &\frac{p_{11}}{p_{11}+p_{12}}X^{(1)}_{1,1}+\frac{p_{12}}{p_{11}+p_{12}}X^{(1)}_{1,2}\ge rX^{(1)}_{1,1}+(1-r)X^{(1)}_{1,2}\\
%        \iff &p_{11}X^{(1)}_{1,1}+p_{12}X^{(1)}_{1,2}\ge (p_{11}+p_{12})\big(rX^{(1)}_{1,1}+(1-r)X^{(1)}_{1,2}\big)\\
%        \iff & p_{12}r(X_{1,2}^{(1)}-X_{1,1}^{(1)})\ge p_{11}(1-r)(X_{1,2}^{(1)}-X_{1,1}^{(1)})\\
%        \iff & p_{12}r\ge p_{11}(1-r)\\
 %       \iff &p_{12}\frac{X_{2,2}^{(1)}-X_{1,2}^{(1)}}{X_{1,1}^{(1)}-X_{1,2}^{(1)}+X_{2,2}^{(1)}-X_{2,1}^{(1)}}\ge p_{11}\frac{X_{1,1}^{(1)}-X_{2,1}^{(1)}}{X_{1,1}^{(1)}-X_{1,2}^{(1)}+X_{2,2}^{(1)}-X_{2,1}^{(1)}}\\
 %       \iff & p_{12}(X_{2,2}^{(1)}-X_{1,2}^{(1)})\le p_{11}(X_{1,1}^{(1)}-X_{2,1}^{(1)})
%    \end{align*}
    \begin{align*}
        \E^{(1)}(p)&\ge \E^{(1)}(\tilde{p})\\
        \iff \E^{(1)}_{1+}(p)&\ge\E^{(1)}_{1+}(\tilde{p})\\
        \iff \frac{p_{11}}{p_{11}+p_{12}}X^{(1)}_{1,1}+\frac{p_{12}}{p_{11}+p_{12}}X^{(1)}_{1,2}&\ge rX^{(1)}_{1,1}+(1-r)X^{(1)}_{1,2}\\
        \iff p_{11}X^{(1)}_{1,1}+p_{12}X^{(1)}_{1,2}&\ge (p_{11}+p_{12})\big(rX^{(1)}_{1,1}+(1-r)X^{(1)}_{1,2}\big)\\
        \iff p_{12}r(X_{1,2}^{(1)}-X_{1,1}^{(1)})&\ge p_{11}(1-r)(X_{1,2}^{(1)}-X_{1,1}^{(1)})\\
        \iff p_{12}r&\ge p_{11}(1-r)\\
        \iff p_{12}\frac{X_{2,2}^{(1)}-X_{1,2}^{(1)}}{X_{1,1}^{(1)}-X_{1,2}^{(1)}+X_{2,2}^{(1)}-X_{2,1}^{(1)}}&\ge p_{11}\frac{X_{1,1}^{(1)}-X_{2,1}^{(1)}}{X_{1,1}^{(1)}-X_{1,2}^{(1)}+X_{2,2}^{(1)}-X_{2,1}^{(1)}}\\
        \iff p_{12}(X_{2,2}^{(1)}-X_{1,2}^{(1)})&\le p_{11}(X_{1,1}^{(1)}-X_{2,1}^{(1)})
    \end{align*}
    The second inequality yields similarly
    \[ p_{21}(X_{2,2}^{(2)}-X_{2,1}^{(2)})\le p_{11}(X_{1,1}^{(2)}-X_{1,2}^{(2)}).\]
    
    % \begin{align*}
    %     \E^{(2)}(p)&\ge \E^{(2)}(\tilde{p})\\
    %     \iff \E^{(2)}_{+1}(p)&\ge\E^{(2)}_{+1}(\tilde{p})\\
    %     \iff \frac{p_{11}}{p_{11}+p_{21}}X^{(2)}_{1,1}+\frac{p_{21}}{p_{11}+p_{21}}X^{(2)}_{2,1}&\ge qX^{(2)}_{1,1}+(1-q)X^{(2)}_{2,1}\\
    %     \iff p_{11}X^{(2)}_{1,1}+p_{21}X^{(2)}_{2,1}&\ge (p_{11}+p_{21})\big(qX^{(2)}_{1,1}+(1-q)X^{(2)}_{2,1}\big)\\
    %     \iff p_{21}q(X_{2,1}^{(2)}-X_{1,1}^{(2)})&\ge p_{11}(1-q)(X_{2,1}^{(2)}-X_{1,1}^{(2)})\\
    %     \iff p_{21}q&\le p_{11}(1-q)\\
    %     \iff p_{21}\frac{X_{2,2}^{(2)}-X_{2,1}^{(2)}}{X_{1,1}^{(2)}-X_{2,1}^{(2)}+X_{2,2}^{(2)}-X_{1,2}^{(2)}}&\le p_{11}\frac{X_{1,1}^{(2)}-X_{1,2}^{(2)}}{X_{1,1}^{(2)}-X_{2,1}^{(2)}+X_{2,2}^{(2)}-X_{1,2}^{(2)}}\\
    %     \iff p_{21}(X_{2,2}^{(2)}-X_{2,1}^{(2)})&\le p_{11}(X_{1,1}^{(2)}-X_{1,2}^{(2)})
    % \end{align*}

    Now we will use that $p$ is a DE.
    \begin{align*}
        0&=p_{11}p_{21}(X^{(1)}_{1,1}-X^{(1)}_{2,1})+p_{11}p_{22}(X^{(1)}_{1,1}-X^{(1)}_{2,2}) \\
        &\quad +p_{12}p_{21}(X^{(1)}_{1,2}-X^{(1)}_{2,1})+p_{12}p_{22}(X^{(1)}_{1,2}-X^{(1)}_{2,2})\\
        &\ge p_{12}p_{21}(X^{(1)}_{2,2}-X^{(1)}_{1,2})+p_{11}p_{22}(X^{(1)}_{1,1}-X^{(1)}_{2,2})\\ 
        &\quad +p_{12}p_{21}(X^{(1)}_{1,2}-X^{(1)}_{2,1})+p_{11}p_{22}(X^{(1)}_{2,1}-X^{(1)}_{1,1})\\
        &=(X^{(1)}_{2,2}-X^{(1)}_{2,1})(p_{12}p_{21}-p_{11}p_{22})
    \end{align*}
    Using the fact that $X^{(1)}_{2,2}<X^{(1)}_{2,1}$, we get that $0\le p_{12}p_{21}-p_{11}p_{22}$.

    Similarly, using the second equality of $p$ being a DE and the fact that $X^{(2)}_{2,2}>X^{(2)}_{1,2}$, we get that $0\ge p_{12}p_{21}-p_{11}p_{22}$.

    % \begin{align*}
    %     0&=p_{11}p_{12}(X^{(2)}_{1,1}-X^{(2)}_{1,2})+p_{11}p_{22}(X^{(2)}_{1,1}-X^{(2)}_{2,2})\\
    %     &\quad +p_{21}p_{12}(X^{(2)}_{2,1}-X^{(2)}_{1,2})+p_{21}p_{22}(X^{(2)}_{2,1}-X^{(2)}_{2,2})\\
    %     &\ge p_{21}p_{12}(X^{(2)}_{2,2}-X^{(2)}_{2,1})+p_{11}p_{22}(X^{(2)}_{1,1}-X^{(2)}_{2,2})\\
    %     &\quad +p_{21}p_{12}(X^{(2)}_{2,1}-X^{(2)}_{1,2})+p_{11}p_{22}(X^{(2)}_{1,2}-X^{(2)}_{1,1})\\
    %     &=(X^{(2)}_{2,2}-X^{(2)}_{1,2})(p_{12}p_{21}-p_{11}p_{22}).
    % \end{align*}
    %Using the fact that $X^{(2)}_{2,2}>X^{(2)}_{1,2}$, we get that $0\ge p_{12}p_{21}-p_{11}p_{22}$.

    Combining those inequalities yields $0=p_{12}p_{21}-p_{11}p_{22}$ which corresponds to $p$ being an independent strategy. Since $p$ has expected values at least as high as $\tilde{p}$, it is already a NE.
    As $\tilde{p}$ is a unique NE we conclude that $p =\tilde{p}$. Therefore, no DE can dominate the NE.
\end{proof}

\subsection*{Classification of DE dominating NE} We are now ready to prove the main theorem of this section.
\begin{theorem}\label{theorem:classification-of-dominating-DE}
    Let $\gamma$ be a $2 \times 2$ strategy differentiating game. Then $\gamma$ has a DE $p$ which dominates all NE of $\gamma$ if and only if one of the following conditions apply.
    \begin{enumerate}
        \item $\gamma$ is part of the PDF;
        \item the conditions of \cref{lem:no-bound-NE} apply.
    \end{enumerate}
    In particular, $p$ can be chosen to be a pure strategy.
\end{theorem}

\begin{proof}
    If one of the conditions apply, then the claim follows by \cref{lem:PDF_dom} and \cref{lem:no-bound-NE}.

    So suppose both conditions do not apply. We then use the case distinction of \cite{Topology2x2Games2006} on the number of pure NE. If $\gamma$ has 2 pure NE, then there cannot be a DE dominating all NE by \cref{lem:2pureNE}. If $\gamma$ has exactly 1 pure NE and is not part of the PDF, then by \cref{def:pdf}, it is optimal among pure strategies, i.e., it is not Pareto-dominated by any vertex. The claim follows from \cref{lem:1pNE_vertex_optimal}. If, finally, $\gamma$ has no pure NE and the conditions of \cref{lem:no-bound-NE} do not apply, then the claim follows with \cref{lem:no_pure_only_vertex}.
\end{proof}

\section{Deciding the General Case}\label{sec:general}

We now move on to arbitrary games $\gamma \in \Gamma$. A priori, it is not clear how to check whether a given $p \in \Delta(S)$ is a limDE: there may be an infinite amount of sequences for which to check the conditions in \eqref{eq:limDE}. However, we can make use of the characterization given by \cref{thm:lexDE_limDE} and, instead, search for a suitable Popper measure satisfying \eqref{eq:lexDE}.
This is decidable, since the conditions on a Popper measure to be a lexDE can be checked efficiently.

For a given probability distribution $p\in \Delta(S)$ the only domain element for which a Popper measure $P$ extending it needs to be defined are $P(A \mid B)$ for $p(B) = 0$. By \cref{lem:lex_popper}, we can also construct a corresponding lexicographic probability $(\lambda_0, \dots, \lambda_q)$ with $\lambda_0 = p$. For this we let $T$ be the set of marginals where $p$ is defined. We will consider the class of ordered partitions $(T_0,\dots,T_q)$ of $T$ where each $T_i$ corresponds to the domain of $\lambda_i$. In the following we will suppose that there is a computable function \texttt{getModels} which on input $T \subseteq S$ returns a list of all such partitions.
% Such partitions can be generated by some function \texttt{getModels} which we will use in the following. 

\begin{theorem}\label{theorem:algorithm-deciding-DE}
    Let $\gamma\in \Gamma$ be a game. Then \cref{alg:dec_DE} decides whether a given point $p \in \Delta(S)$ is a DE.
\end{theorem}

\begin{breakablealgorithm}
\caption{Brute-force algorithm for deciding DE}
\label{alg:dec_DE}
\begin{algorithmic}[1]
    \Statex \textbf{Setting:} $S$ set of strategies, $X$ payoff matrices
    \Statex \textbf{Input:} $p$ probability distribution
    \If{$\E^{(i)}(p) \neq \E^{(i)}_{s_i}(p)$ for some $i \in I$, $s_i \in S_i$ with $p(s_i) > 0$}
        \State \textbf{return} False
    \Else
        \State $M \gets \texttt{getModels}\big(S\setminus \supp(p)\big)$
        \For{$m$ in $M$}
            \For{every degree $d$ in $m$}
                \State $J := \{s \in S : \deg(s) = d\}$
                \State introduce variables $q_s$ for all $s \in J$
                \State solve the linear system of inequalities given by \label{l:system}
                \Statex $\begin{cases}
                    s \in J: & 1\leq q_s   \\
                    i \in I : p(s_i) = 0, \deg(s_i)=d: &\left(\sum_{s\in J} q_{(s_i,s_{-i})}\right)\E^{(i)}(p) \geq \sum_{s\in J} q_{(s_i,s_{-i})} X_{s_i,s_{-i}}^{(i)} 
                \end{cases}$
                \If{there exists no solution} % return 
                    \State \textbf{continue} to next $m \in M$
                \EndIf
            \EndFor
            \State return \textbf{True}
        \EndFor
        \State return \textbf{False}
    \EndIf
\end{algorithmic}
\end{breakablealgorithm}

\begin{proof}[Proof of \cref{theorem:algorithm-deciding-DE}]
    Let $P \in \popp^\ast(S)$ correspond to $p$. By \cref{lem:lex_popper}, there exists a corresponding lexicographic probability $\lambda$. Then, without loss of generality, we can assume $\lambda$ to be defined everywhere, so that every $A\subseteq S$ has finite degree $\deg(A)$, 
    and $p$ is a DE if and only if, for all players~$i$ and for all $s_i\in S_i$, we have $\E^{(i)}(P)\ge \E_{s_i}^{(i)}(P)$. Hence, for every ordered partition $(T_1,\dots,T_q)$ of $S$ it suffices to check all lexicographic probabilities such that $\supp(\lambda_k) = T_k$. For any such fixed ordered partition, and for each degree $1\leq d \leq q$, the family of compatible lexicographic probabilities is described by a system of linear inequalities (line~\ref{l:system}) in the unknowns $q_s$ indexed by the set 
    \begin{equation*}
        J : = \{s\in S : \deg (s) = d\}.
    \end{equation*}
    In general, one would demand $0 < q_s \leq 1$ and $\sum_{s\in J} q_s=1$, so that the derived solution is indeed a probability measure. However, to relax the imposed constraints, one can observe that a given such solution can always be normalized so that the conditions $1 \leq q_s$ suffice. \cref{alg:dec_DE} goes on to solve those systems of linear inequalities for every degree. If there exists some ordered partition $m$ of $S \setminus \supp(p)$ such that all the corresponding linear inequalities have at least one solution, then $p$ can be extended to a Popper measure in $\popp^\ast$ that is a DE. 

    Solving the system of inequalities (line~\ref{l:system}) can be interpreted as minimizing a constant function over a given polyhedron. It is known that such problems are decidable \cite{LinearProgramming1997}. 
\end{proof}

While \cref{alg:dec_DE} is quite straightforward since it iterates over all elements in \texttt{getModels}, this leads to several repeated or unnecessary computations. In \cref{alg:dec_DE_improved}, we improve on the computational cost by reducing the number of linear optimizations performed. It  starts with $p$ and iteratively extends it. The algorithm keeps track of vanishing marginals and checks the system of linear inequalities for the new degree. Instead of checking many systems of linear inequalities multiple times in \cref{alg:dec_DE}, \cref{alg:dec_DE_improved} can often discard groups of ordered partitions already by their first few sets. While we do not have a theoretical estimate on the improvement, the new version is several times faster in practice. An implementation of \cref{alg:dec_DE_improved} can be found on Zenodo \cite{de_test}.

\begin{breakablealgorithm}
\caption{Iterative Popper extensions algorithm for deciding DE}
\label{alg:dec_DE_improved}
\begin{algorithmic}[1]
    \Statex \textbf{Setting:} $S$ set of strategies, $X$ payoff matrices
    \Statex \textbf{Input:} $p$ probability distribution
    \If{$\E^{(i)}(p) \neq \E^{(i)}_{s_i}(p)$ for some $i \in I$, $s_i \in S_i$ with $p(s_i) > 0$}
        \State \textbf{return} False
    \Else
        \State $M \gets p$
        \While{ $M \neq \emptyset$}
            \State $\hat{m} \gets M$.\texttt{pop}$()$
            \For{$m$ is possible extension of $\hat{m}$ with new degree $d$}
                \If {no new vanishing marginal resolved} 
                    \State \textbf{continue} to next $m$
                \EndIf
                \State $J := \{s \in S : \deg(s) = d\}$
                \State introduce variables $q_s$ for all $s \in J$
                \State solve the linear system of inequalities given by
                \Statex $\begin{cases}
                    s \in J: & 1\leq q_s   \\
                    i \in I : p(s_i) = 0, \deg(s_i)=d: &\left(\sum_{s\in J} q_{(s_i,s_{-i})}\right)\E^{(i)}(p) \geq \sum_{s\in J} q_{(s_i,s_{-i})} X_{s_i,s_{-i}}^{(i)} 
                \end{cases}$
                \If {exists solution and no vanishing marginals left}
                    \State return \textbf{True}
                \ElsIf {exists solution and some vanishing marginals left}
                    \State $M \gets M \cup \{m\}$
                \EndIf
            \EndFor
        \EndWhile
        \State return \textbf{False}
    \EndIf
\end{algorithmic}
\end{breakablealgorithm}

%In \cite[p.~16]{GeometryDependencyEquilibria2022}, it has been proven that the payoff region of the Spohn variety intersected with the interior of the probability simplex is a semialgebraic set. 
Clearly, the set of totally mixed dependency equilibria is a semialgebraic set and by Tarski-Seidenberg, so is its projection to the payoff region.
Using \cref{thm:lexDE_limDE} and \cref{lem:lex_popper}, we can apply the Tarski--Seidenberg theorem on quantifier elimination to obtain the following generalization.

\begin{corollary}
    The set of DE of a game $\gamma \in \Gamma$ is a semi-algebraic set, and the same is true for its projection to the payoff region.
\end{corollary}

\begin{proof}
    Using \cref{theorem:algorithm-deciding-DE}, we can define the DE of $\gamma$ with the following first-order formula where $p$ are the free variables.
    \[ \bigvee_{\substack{m \in \texttt{getModels}(S) \\ m = (T_0,T_1,\dots,T_k)}} \quad \bigwedge_{d = 0}^k \exists \{q_s : s \in T_d \}. \ \varphi_d \]
    The $\varphi_d$ are defined as follows. First, we define $\psi_d$ as
    \[  \bigwedge_{i \in I}\bigwedge_{\substack{s_i \in S_i \\ \deg(s_i) = d }}\left(\sum_{s\in T_d} q_{(s_i,s_{-i})}\right)\E^{(i)}(p) \geq \sum_{s\in T_d} q_{s_i,s_{-i}} X_{(s_i,s_{-i})}^{(i)} .\]
    Now, for $d = 0$ we let $\varphi_0$ be equal to
    \[ \psi_0 \land \sum_{s \in T_0}p(s) = 1 \land \bigwedge_{s\in T_0} 0 < p(s) = q_s.\]
    This states that $p$ is a probability distribution and the $q_s$ extent $p$. For $0 < d \leq k$, we let $\varphi_d$ be equal to \[ \psi_d \land \bigwedge_{s \in T_d} 1 \leq q_s. \]
    
    Using the Tarski--Seidenberg theorem \cite{AlfredTarskisElimination1988}, this formula is equivalent to a quantifier\=/free formula. This shows that the set of DE is semi\=/algebraic. With the same theorem we can extend this result to the projection of DE to the payoff region.
\end{proof}

\section*{Acknowledgments}
This work was started at the ``Dive into research'' summer school that took place from August 10th to September 18th at the Max Planck Institute of Molecular Cell Biology and Genetics in Dresden, Germany. We would like to thank Ben Hollering, Aida Maraj, and Irem Portakal for organizing this event and the DFG priority program SPP~2458 ``Combinatorial Synergies'' for providing financial support during the event. We would also like to thank Irem Portakal for introducing us to this problem and for providing several interesting ideas, most of which have made their way into this work.

\printbibliography

\end{document}